\documentclass[11pt,reqno,letterpaper]{amsart}

\usepackage[T1]{fontenc}
\usepackage{times}
\usepackage{amssymb}
\usepackage[textwidth=6.1in,textheight=8.85in,centering,headsep=18pt,footskip=28pt]{geometry}
\usepackage{microtype}
\usepackage{needspace}
\usepackage[round,authoryear]{natbib}
\usepackage{xcolor}
\definecolor{inkblue}{HTML}{174675}
\usepackage[colorlinks=true,allcolors=inkblue,bookmarksnumbered=true]{hyperref}
\usepackage{bookmark}
\usepackage{doi}
\usepackage[capitalise,nameinlink,noabbrev]{cleveref}

\hypersetup{
  pdftitle={Transformers Are Hard for Machines, Not Only for Circuits},
  pdfauthor={Yaohui Lin and Dimitrios Myrisiotis},
  pdfkeywords={circuit complexity, algebraic complexity, Word-RAM, lower bounds,
    computational complexity, numerical computation, transformers, matrix multiplication}
}
\AddToHook{env/abstract/begin}{}

\newcommand{\byline}[2]{%
  \begin{tabular}[t]{@{}c@{}}\large #1\\[2pt]\small #2\end{tabular}}
\makeatletter
\renewcommand{\@settitle}{%
  \begin{center}\fontsize{17}{20}\selectfont\bfseries\@title\end{center}%
  \vspace{8pt}}
\renewcommand{\@setauthors}{%
  \begingroup
  \def\and{\hspace{4em}}%
  \begin{center}\authors\end{center}%
  \vspace{4pt}%
  \endgroup}
\renewcommand{\section}{\@startsection{section}{1}{\z@}%
  {1.05\linespacing \@plus .35\linespacing}{.55\linespacing}%
  {\normalfont\large\scshape\centering}}
\renewcommand{\subsection}{\@startsection{subsection}{2}{\z@}%
  {.85\linespacing \@plus .2\linespacing}{.32\linespacing}%
  {\normalfont\bfseries\raggedright}}
\makeatother

\ExplSyntaxOn
\NewDocumentCommand{\paperlink}{m}{
  \tl_set:Nn \l_tmpa_tl {#1}
  \regex_replace_once:nnN { \A https?:// ([^/]+) / .* } { \1 } \l_tmpa_tl
  \href{#1}{\tl_use:N \l_tmpa_tl}
}
\ExplSyntaxOff

\newtheorem{theorem}{Theorem}[section]
\newtheorem{proposition}[theorem]{Proposition}
\newtheorem{lemma}[theorem]{Lemma}
\newtheorem{corollary}[theorem]{Corollary}

\theoremstyle{definition}
\newtheorem{definition}[theorem]{Definition}

\theoremstyle{remark}
\newtheorem{remark}[theorem]{Remark}

\newtheoremstyle{restated}{\medskipamount}{\medskipamount}{\itshape}{}{\bfseries}{.}{ }{\thmnote{#3}}
\theoremstyle{restated}
\newtheorem*{rst}{}

\crefname{appendix}{Appendix}{Appendices}
\Crefname{appendix}{Appendix}{Appendices}
\allowdisplaybreaks[2]
\title[Transformers Are Hard for Machines, Not Only for Circuits]%
  {Transformers Are Hard for Machines,\\Not Only for Circuits}
\author[Yaohui Lin]{\byline{Yaohui Lin}{South China Normal University}}
\author[Dimitrios Myrisiotis]{\byline{Dimitrios Myrisiotis}{Great Bay University}}

\begin{document}

\begin{abstract}
Saha, Xu, Ye, and Yu construct a transformer that no extended arithmetic circuit computes in fewer than $LH \cdot N^{\omega - o(1)} - O(LH \cdot N^2)$ gates when $\omega > 2$, and ask whether the bound survives in the Word-RAM model, whose algorithms branch on the values they compute.
We prove one theorem, and a corollary answers their question for the numerically-branched algorithms defined next, with time lower bound $LH\cdot N^{\omega-o(1)}$ for all $\omega\ge2$.

Call a Word-RAM algorithm numerically-branched if its operations on real cells come from $\{+, -, \times, /, \exp, \ln\}$ and a real value reaches word memory only in two ways.
One is a comparison; the other is a read of its bits by a function whose level sets are countable unions of intervals.
Rectified activations, argmax, threshold masking, and top-$k$ retrieval are all computed by numerically-branched algorithms.

The theorem: if every extended arithmetic circuit agreeing with a function $f$ on \emph{some} nonempty open subset of a region has size at least $s$, then every numerically-branched algorithm computing $f$ on the whole region takes time at least $s$.
Every circuit lower bound whose reduction reads only local information therefore transfers.
There is no hypothesis on $f$, because the proof works with the algorithm's own trace.
On a region where every comparison and every bit-read has a fixed outcome, that trace is a fixed circuit, and the region is built by nested shrinking rather than by a genericity assumption.
The theorem has four consequences, for the transformer of Saha et al., its sigmoid and gated-linear-unit variants, rectified-linear-unit variants on an open piece where every rectifier is active and the perceptron is the identity, and $N \times N$ real matrix multiplication.
\end{abstract}

\maketitle
\vspace{-10pt}

\section{Introduction}
\label{sec:intro}

The cost of evaluating a transformer \citep{VSP17} is a question of practical as well as theoretical interest.
A substantial line of work establishes hardness for the subproblems associated with attention \citep{KWH23, AS23, AS24}, and \citet{SXYY26} prove a bound for a transformer that reaches the matrix-multiplication exponent $\omega$.
Their transformer has $L$ layers with $H$ heads each and embedding dimension $m = \Theta(N)$, where $N$ is the sequence length.
The head outputs within each layer are added (summation aggregation).
When $\omega > 2$, every extended arithmetic circuit (eAC) computing it has size at least $LH \cdot N^{\omega - o(1)} - O(LH \cdot N^2)$ \citep[Theorem~5.1]{SXYY26}.
Up to the additive term this bound matches the natural algorithm, which computes each head independently by fast matrix multiplication in time $LH \cdot N^{\omega + o(1)}$.

The eAC model is algebraic.
A circuit is a straight-line program on exact real numbers over the fixed alphabet $\{+, -, \times, /, \exp, \ln\}$.
Their proof uses the Extended Baur--Strassen Theorem for partial derivatives \citep[Theorem~4.4]{SXYY26}, which carries the classical theorem of \citet{BS83} to circuits with $\exp$ and $\ln$ gates.
Algorithms on word machines can branch on the values they compute.
Whether the exponent-$\omega$ bound survives in the Word-RAM model is the question \citet[Section~6]{SXYY26} leave open.
Comparison outcomes or bits of numerical representations may select later operations and memory addresses.
These choices let evaluation algorithms adapt their work to intermediate values, expanding the strategies a lower bound must cover.

Our main theorem yields a corollary that answers the question of \citet{SXYY26} for the numerically-branched algorithms defined below.
The theorem is a transfer principle: a regional lower bound against circuits becomes a time lower bound against numerically-branched machines.
The transfer is possible because the extraction of matrix products from derivatives of the circuit's output can be made \emph{local}.
It uses derivatives near a point, so the algorithm's trace need only agree with the target on an open region of input space.

\subsection{Our Results}
\label{sec:results}

\subsubsection*{The Model}
The machine has two memories: numerical cells containing exact real numbers and word cells supporting the standard Word-RAM operations.
Control flow and addresses depend on word cells.
The following informal definition summarizes the interface between the two memories; \Cref{def:branched,def:cast} give the full model.

\begin{definition}[Numerically-branched algorithms, informal]
\label[definition]{idef:branched}
A \emph{numerically-branched Word-RAM algorithm} operates on real cells using $\{+,-,\times,/,\exp,\ln\}$ and writes comparison outcomes into word cells.
With \emph{bit-reading}, it may also apply a fixed map $\chi:\mathbb{R}\to\{0,1\}^{w}$ whose level sets are countable unions of intervals, and write the resulting word into word memory.
Here $w$ is the word size fixed by the input shape.
A word may select a real constant to be written into a numerical cell.
\end{definition}

This interface admits comparisons, rounding to a fixed representation, and extraction of its bits or fields.
It supports rectified activations and top-$k$ selection, as well as softmax stabilization by subtracting a row maximum.
The numerical arithmetic remains exact; reading a rounded representation is an operation within this model.

\subsubsection*{The Theorem}
\begin{theorem}[Lifting regional circuit bounds, informal; \Cref{thm:lifting}]
\label[theorem]{ithm:lifting}
Let $f$ be defined on a nonempty open set $P_*$.
If every extended arithmetic circuit agreeing with $f$ on some nonempty open subset of $P_*$ has size at least $s$, then every numerically-branched Word-RAM algorithm with bit-reading computing $f$ on $P_*$ has worst-case time at least $s$.
\end{theorem}

The hypothesis is a \emph{regional} circuit bound: it must hold on every open subset where a circuit agrees with the target.
This is the natural form of a lower bound proved by extracting information from derivatives near a point.
The theorem applies to arbitrary targets, including piecewise analytic functions, because continuity enters through the machine's arithmetic trace.
A computation taking $T_A$ steps yields a circuit with at most $T_A$ gates.

\subsubsection*{Consequences}
The main application preserves the full dependence on the number of layers and heads.

\begin{corollary}[Transformer evaluation, informal; \Cref{thm:branched}]
\label[corollary]{icor:branched}
Suppose $\omega\ge2$.
Every numerically-branched Word-RAM algorithm with bit-reading computing the softmax transformer of \citet[Theorem~5.1]{SXYY26} takes time at least
\[
LH\cdot N^{\omega-o(1)}.
\]
\end{corollary}

The bound matches the matrix-multiplication exponent across all $LH$ heads.
Thus the bound holds even when the algorithm uses intermediate numerical values to choose its operations and memory accesses.

The same extraction extends to the sigmoid and gated-linear-unit constructions of \citet{SXYY26}.
For ReLU perceptrons, an open region on which the perceptrons act as identities is enough to retain the bound; \Cref{cor:relu-mlp} specifies the parameters and \Cref{rem:relu-conditions} constructs such a region.
The ReLU construction demonstrates that one hard open piece can determine the worst-case cost of a piecewise analytic target.
For matrix multiplication itself, the transfer takes an especially simple form.

\begin{corollary}[Matrix multiplication, informal; \Cref{cor:matmul}]
\label[corollary]{icor:matmul}
Suppose $\omega\ge2$.
Every numerically-branched Word-RAM algorithm with bit-reading multiplying two $N\times N$ real matrices takes time at least $N^{\omega-o(1)}$.
\end{corollary}

\subsection{Our Techniques}
\label{sec:techniques}

We build the region by nested shrinking.
Starting from the base domain $P_*$, we process the comparisons one at a time.
Each step replaces the current open set by a nonempty open subset on which the next comparison has a single outcome.
A comparison whose two sides are equal throughout the current set already has a constant outcome, so we keep the set unchanged.
After at most $T_A$ steps, where $T_A$ is the algorithm's running time, the entire execution is fixed on a nonempty open set.
Its numerical operations form an eAC of size at most $T_A$ that agrees with the target there.

Bit-reading fits the same construction.
Take the current region to be an open ball and let $v$ be the value being read, viewed as a continuous function of the input.
If $v$ varies, its image contains a nondegenerate interval.
The fibers of $\chi$ cover that interval by countably many intervals, so one fiber contains an open subinterval of the image.
Restricting to its preimage fixes the extracted word.
Constant injections are then fixed constants, and each arithmetic step becomes one circuit gate.
\Cref{sec:lifting} gives the formal argument.

Three adjustments to the extraction of \citet{SXYY26} are required, because their argument assumes a circuit evaluable everywhere.
The first two are local forms of their differentiation and division-elimination theorems (\Cref{thm:baur-strassen,lem:eac-to-ac}).
The third, deferring the slice substitution, is the technical heart of the transformer corollary.
Their construction adds auxiliary variables to the attention scores and sets them to zero early in the extraction.
We defer that substitution until after the circuit has been made division-free.
\Cref{sec:consequences} gives the extraction and its cost.

\subsection{Other Related Work}
\label{sec:related}

Several papers establish hardness for attention under the Strong Exponential Time Hypothesis (SETH) or its consequences.
\citet{KWH23} show that self-attention requires time quadratic in the sequence length, even when it is computed only approximately.
\citet{AS23} characterize how entry bounds govern the complexity of approximate attention.
\citet{ASg24} study this dependence for gradient computation, and \citet{AS24} study higher-order attention through Kronecker products.
\citet{AY25} shift the target from the cost of attention to the cost of the task.
\citet{GHSXY26} study attention at arbitrary temperatures.
For a single head at polynomial embedding dimension, they match the cost of rectangular matrix multiplication up to subpolynomial factors under the Generalized High-Dimensional Orthogonal Vectors Hypothesis.
A separate literature bounds what a transformer can represent \citep{MS23,HAF22,SMWCA24}.

\citet{Str73b} studies branching and program length, with straight-line-program length as the invariant.
\citet[Chapter~10]{BCS97} give a textbook treatment using computation trees with equality tests and the degree bound.
\citet{MR81} simulate a random-access machine over $\{+, -, \times\}$ that evaluates a polynomial by a straight-line program with no loss of time.
\citet{SY76} bound the number of square-root operations in a program with comparisons by analytic continuation.

\citet{BAG01} carry Ben-Or's topological method to algebraic random-access machines over $\{+, -, \times, /\}$ or over $\{+, -, \times, \lfloor \cdot \rfloor\}$, each optionally extended by a test for integrality, and \citet{MST91} likewise lift a tree bound proved in the presence of floor.
\citet{FHM01} prove depth lower bounds for dynamic evaluation of polynomial targets over an algebraically closed field that hold even when branching is free.
This allows the bounds to transfer to the integer RAM.
A machine following a fixed comparison path executes one straight-line program, as in the Blum--Shub--Smale model \citep{BSS89}.
Work on the hardness of polynomial equation solving also studies branching-free algorithms \citep{CGHMP03}.

Casting a real to an integer is excluded from the standard real RAM because a unit-cost machine that reads its registers both as numbers and as bit vectors decides $\mathsf{PSPACE}$ in polynomial time~\citep{HS74}.
Truncation can also accelerate arithmetic computation.
Given $k$ and an integer greater than $2^{2^k}$, \citet{BMST92} compute $2^{2^k}$ in $\Theta(\sqrt{k})$ operations using truncation; without truncation, the bound is $\Omega(k)$.
\Cref{def:cast} admits both in bounded forms: a fixed function of a real value into one $w$-bit word, and a real constant selected by a word.
\citet{EHM24} define a real RAM with exactly our split into word and real memory, word-addressed indexing into the real array, and comparison-driven control flow.

\citet{Koi00} and \citet{Bur01} discuss the computational models underlying these comparisons.
\citet{FK98} show that lower bounds over the reals are not easier than Boolean ones under unrestricted branching.
\citet{ABKM09} characterize what unit-cost real arithmetic with sign tests contributes over a Turing machine.

\subsection{Discussion}
\label{sec:discussion}

\Cref{thm:lifting} is a statement about two models of computation.
Its hypothesis asks only about circuits that agree with the target on some open set, and that is what makes the hypothesis verifiable from a proof that differentiates at a point.
This gives the transfer principle a scope beyond transformers: local derivative information can establish hardness for algorithms with numerical branching.

The interface between numerical values and control flow is central to this transfer.
Comparisons and the admissible bit-reads of \Cref{def:branched,def:cast} allow successive query outcomes to be fixed on an open region, where the algorithm becomes a circuit.
The resulting transformer and matrix-multiplication bounds concern exact evaluation of the stated hard families and hold for all $\omega\ge2$.

\subsection{Open Problems}
\label{sec:op}

The numerically-branched model computes exactly, whereas a floating-point machine rounds every result.
With bit-reading the model can round as well: reading the $w$-bit floating-point encoding of a rounded value is a bit-reading operation, and writing that value back is a constant injection.
This leads to two questions: approximate computation on real inputs and exact computation on a finite grid.

For constant, logarithmic, or polynomial readout precision in $N$, the lifting proof is unchanged when the encoding fits in a shape-dependent $w$-bit word and its level sets are countable unions of intervals.
Rounding the arithmetic itself changes the target; the stated bounds concern exact evaluation of the original target, while rounded or approximate targets require their own regional bounds.
\citet{Li2024Chain} study the expressiveness of finite-precision transformers with chain of thought; our question concerns the time to evaluate a given transformer.

Whether a bound at exponent $\omega$ can survive approximation depends on the precision.
An approximation $Q$ to a product $A B$ of $N \times N$ matrices has error at most $\varepsilon$ in the Frobenius norm if $\|Q - A B\|_F \le \varepsilon \|A\|_F \|B\|_F$.
Sampling $O(1/\varepsilon^2)$ column-row pairs reaches error $\varepsilon$ with constant probability~\citep[Theorem~1]{DKM06}, in time $O(N^2 / \varepsilon^2)$.
When $\varepsilon \ge N^{-\gamma}$ for a constant $\gamma < (\omega - 2)/2$, that time is $N^{\omega - \Omega(1)}$.
At sufficiently fine inverse-polynomial precision, we conjecture that the exponent is unchanged.
Approximate bilinear algorithms provide an algebraic comparison: those of \citet{BCRL79} convert into exact algorithms at the same exponent~\citep{Bin80}, while \citet{LM18} give a quadratic border-rank lower bound for matrix multiplication.

The attention pattern of a hardmax head records for each row the position of its largest score.
This pattern is piecewise constant, so a circuit with no gates agrees with it on every open piece.
Its evaluation cost lies in locating the piece containing the input.
Whether a natural target is hard only in locating the piece remains open.

\subsection{Paper Organization}
\label{sec:organization}

\Cref{sec:prelim} fixes the circuit model and transformer notation and states the construction we lift.
\Cref{sec:lifting} gives the machine model and proves the lifting theorem.
\Cref{sec:consequences} develops the local extraction and derives the machine lower bounds.
\Cref{sec:conclusion} summarizes the resulting transfer from circuit hardness to machine complexity.
Proofs not given in the body are in the appendices, each stated beside the result it establishes.

\section{Preliminaries}
\label{sec:prelim}

For a positive integer $q$, write $[q]:=\{1,\ldots,q\}$.
Throughout, $N$ is the sequence length, $m$ the embedding dimension, $L$ the number of layers, $H$ the number of heads per layer, and $\omega$ the exponent of square matrix multiplication.
The \emph{input shape} of an input is the list of its dimensions, which fixes how many real coordinates it has: for a transformer it consists of the input length, the embedding dimension and the numbers of layers and heads, and for the product of two $N \times N$ matrices it is the number $N$.
Except for \Cref{thm:SXYY-large} below, the results we import from the literature are collected in \Cref{sec:app-imported}, in the form in which we use them.

\begin{definition}[Word-RAM]
\label[definition]{def:wordram}
The Word-RAM with word size $w$ supports unit-cost arithmetic, bitwise, shift, and comparison operations on $w$-bit words; unit-cost random-access reads and writes to memory; and data-dependent control flow.
The word size $w$ is a function of the input shape, large enough that every cell the algorithm uses has a $w$-bit address.
For an algorithm that uses $n^{O(1)}$ cells, where $n$ is the number of input coordinates, $w = \Theta(\log n)$ suffices.
For a transformer with $LH \le N^{O(1)}$, or for $N \times N$ matrix multiplication, this word size is $w = \Theta(\log N)$.
The lifting theorem applies to any word size fixed by the input shape.
\end{definition}

An extended arithmetic circuit is a straight-line program on exact real numbers.

\begin{definition}[Extended arithmetic circuit]
\label[definition]{def:eac}
An \emph{extended arithmetic circuit} (eAC) on inputs $x_1, \ldots, x_n$ is a finite sequence of gates $g_1, \ldots, g_s$.
Each gate $g_t$ applies one operation to one or two operands.
The operation is one of the four arithmetic operations $+, -, \times, /$, which take two operands, or the exponential $\exp$ or the logarithm $\ln$, which take one.
Each operand is an earlier gate $g_1, \ldots, g_{t - 1}$, an input $x_1, \ldots, x_n$, or a real constant.
The \emph{size} of the eAC is $s$, the number of its gates.
An \emph{arithmetic circuit} (AC) is an eAC using only the gates $\{+, -, \times\}$.
The \emph{evaluability domain} of an eAC is the set of inputs at which every $/$ gate has a nonzero denominator and every $\ln$ gate a positive argument.
The circuit defines a function on its evaluability domain.
An eAC \emph{computes} a map $f : S \to \mathbb{R}^k$ on a set $S$ contained in its evaluability domain if $k$ designated wires (gates, inputs, or constants) carry the coordinates of $f(x)$ at every $x \in S$.
\end{definition}

The evaluability domain is open, by induction along the gates, since each condition is a strict inequality on a function continuous on the open set where the earlier gates are defined.
Allowing an input or a constant to be designated costs no gate.
This convention lets the trace of an algorithm that copies an input coordinate to an output slot be read as a circuit of the same size.

The transformers we consider have $L$ layers of $H$ softmax attention heads each.

\begin{definition}[Attention head and transformer]
\label[definition]{def:transformer}
Fix an input length $N$, an embedding dimension $m$, a layer count $L$, and a head count $H$.
A \emph{transformer} is parameterized by weight matrices $W_{Q, h, \ell}, W_{K, h, \ell}, W_{V, h, \ell} \in \mathbb{R}^{m \times m}$ for $h \in [H]$ and $\ell \in [L]$, together with maps $\Psi_{\ell} : \mathbb{R}^m \to \mathbb{R}^m$ applied row-wise.
The \emph{softmax attention head} $(h, \ell)$ is the map $f_{h, \ell} : \mathbb{R}^{N \times m} \to \mathbb{R}^{N \times m}$ given by
\[
f_{h, \ell}(X) = \mathrm{softmax} \left( (X W_{Q, h, \ell}) (X W_{K, h, \ell})^{\top} \right) (X W_{V, h, \ell}),
\]
where $\mathrm{softmax}$ acts on each row of its argument, mapping a row $(a_1, \ldots, a_N)$ to the row with entries $\exp(a_j) / \sum_{j'} \exp(a_{j'})$.
With summation aggregation, in which the outputs of the heads of a layer are added, the transformer maps a token matrix $X^{(0)} \in \mathbb{R}^{N \times m}$ to $X^{(L)}$ through the layer update
\[
X^{(\ell)} = \Psi_{\ell} \!
\left( X^{(\ell - 1)} + \sum_{h = 1}^{H} f_{h, \ell}(X^{(\ell - 1)}) \right), \qquad \ell \in [L],
\]
where $\Psi_{\ell}$ is applied to each row of its argument; we call $X^{(\ell)}$ the \emph{stream} after layer $\ell$.
The maps $\Psi_{\ell}$ are the multi-layer perceptrons (MLPs) of the architecture.
Throughout this paper $\Psi_{\ell} = \mathrm{id}$ unless stated otherwise; this is the setting in which \citet{SXYY26} state the lower bounds we lift.
The exceptions are \Cref{cor:sigmoid-glu} and \Cref{cor:relu-mlp}, where $\Psi_{\ell}$ is a gated linear unit, a one-hidden-layer perceptron with a sigmoid-type activation, or a one-hidden-layer perceptron with rectified-linear-unit activation.
\end{definition}

The construction that \Cref{thm:branched} lifts is the following.

\begin{theorem}[{\citealp[Theorem~5.1]{SXYY26}}]
\label[theorem]{thm:SXYY-large}
There exists a transformer architecture $T$, a map of the token matrix and the weights in the sense of \Cref{def:transformer}, with the following shape.
Its input length is $N + 1$ and its embedding dimension is $m = 2N + 3$; it has $L$ layers of $H$ attention heads each; and its input and output dimension are $2N + 3$.
This transformer satisfies:
\begin{enumerate}
\item $T$ is computable by an eAC, each embedding is computable by an arithmetic circuit of size $O(m)$, and every MLP map is the identity.
\item Every eAC computing $T$ has size at least $LH \cdot N^{\omega - o(1)}$ when $\omega > 2$.
\end{enumerate}
The source states the bound of item~2 as $LH \cdot N^{\omega - o(1)} - O(LH \cdot N^2)$, where the subtracted term is the cost of its own postprocessing.
When $\omega > 2$ that term is absorbed into the $o(1)$ in the exponent, so the two forms of the bound are equivalent.
\end{theorem}

\section{The Lifting Theorem}
\label{sec:lifting}

\subsection{The Numerically-Branched Model}
\label{sec:model}

The model combines exact real arithmetic with a word machine that chooses operations and addresses.
Comparisons write their outcomes into word memory; bit-reading and constant injection extend this interface in \Cref{def:cast}.

\begin{definition}[Numerically-branched Word-RAM, restatement of \Cref{idef:branched}]
\label[definition]{def:branched}
A Word-RAM algorithm is \emph{numerically-branched} if its memory cells are partitioned into \emph{word cells} (storing $w$-bit integers, with $w$ as in \Cref{def:wordram}) and \emph{numerical cells} (storing real numbers), and:
\begin{itemize}
\item[(i)] (Numerical operations are algebraic.) Every operation that writes a numerical cell, other than a copy between numerical cells, takes operands from numerical cells or real constants and is one of the eAC gates of \Cref{def:eac}, that is, one of $\{+, -, \times, /, \exp, \ln\}$.
Division by zero and the logarithm of a nonpositive argument are undefined, and an execution that attempts either is not a valid run.
So an algorithm that is correct on a set of inputs performs neither of these undefined operations at any input of that set.
\item[(ii)] (Word--numerical crossings are restricted to two kinds.) The only operations that cross the partition between word cells and numerical cells are:
\begin{itemize}
\item \emph{Comparisons:} operations that read two numerical cells, or a numerical cell and a real constant, holding values $v_1$ and $v_2$, and write a $0/1$ word recording the outcome of a fixed comparison, one of $v_1 < v_2$, $v_1 \le v_2$, or $v_1 = v_2$;
\item \emph{Indexed access:} reads or writes of a numerical cell at an address held in a word cell, treating the numerical cell's value as an opaque real number and writing no word cell.
\end{itemize}
\item[(iii)] (Word cells are unrestricted, and control flow may depend on them and on nothing else.)
Word cells and numerical cells occupy separately addressed memories.
Word cells are read, written, and combined by the full standard Word-RAM instruction set of \Cref{def:wordram}, including indirect addressing within word memory and indexed jumps.
Branching may depend on them, including on word cells obtained as outputs of comparisons, and on no other state.
The initial contents of word memory depend only on the input shape; the real input occupies numerical cells.
\item[(iv)] (Numerical cells are input, written, or constant.)
Every numerical cell the algorithm reads, the output cells included, is an input coordinate, the output of an earlier numerical operation of this execution, or a real constant fixed by the input shape.
No numerical cell other than the input cells is preloaded with an input-dependent value.
The output coordinates are read, when the algorithm halts, from a designated output region of numerical cells disjoint from the cells holding the input.
The algorithm is deterministic.
\end{itemize}
\end{definition}

Bit-reading records information about a numerical value in a word, and constant injection converts a word into a selected real constant.

\begin{definition}[Bit-reading operations]
\label[definition]{def:cast}
A \emph{bit-reading} operation reads one numerical cell holding a value $v \in \mathbb{R}$ and writes to a word cell the value $\chi(v)$, where $\chi : \mathbb{R} \to \{0, 1\}^{w}$ is a fixed function each of whose fibers, or level sets, is a countable union of intervals.
A map with unbounded range, such as the floor function, is admitted in the truncated form the machine can store, $\lfloor v \rfloor$ reduced modulo $2^{w}$ or saturated at the ends, which has the same fibers up to that identification.
A \emph{constant-injection} operation writes into a numerical cell a real constant determined by the contents of a word cell.
A \emph{numerically-branched algorithm with bit-reading} is a numerically-branched Word-RAM algorithm additionally permitted these operations, which widen \Cref{def:branched}(i) and (ii) by these two crossings of the partition and \Cref{def:branched}(iv) by the injected constants.
\end{definition}

Every bit-level read at a position fixed by the program falls under \Cref{def:cast}.
The floor function, truncation or rounding to any fixed precision, and the extraction of any bit or field of a fixed-point or floating-point representation are all functions of the value whose fibers are countable unions of intervals.

\subsection{The Theorem}
\label{sec:lifting-thm}

A regional circuit bound supplies the machine lower bound on the same base domain $P_*$.

\begin{theorem}[Numerically-branched Word-RAM Lifting, restatement of \Cref{ithm:lifting}]
\label[theorem]{thm:lifting}
Let $P_* \subseteq \mathbb{R}^D$ be a nonempty open subset, let $f$ be a function defined at least on $P_*$ with values in $\mathbb{R}^k$, and let $s > 0$.
Suppose that every eAC $C$ satisfying
\begin{itemize}
\item the evaluability domain of $C$ contains a nonempty open subset $U \subseteq P_*$, and
\item $C(z) = f(z)$ for every $z \in U$,
\end{itemize}
has size $|C| \geq s$.
Then every numerically-branched Word-RAM algorithm with bit-reading (\Cref{def:cast}) computing $f$ on $P_*$ (halting and outputting $f(z)$ on every input $z \in P_*$, with behavior elsewhere unconstrained) has worst-case time at least $s$.
\end{theorem}

\begin{proof}
Let $A$ compute $f$ on $P_*$.
Fix the input shape and let $T_A$ be its worst-case running time on $P_*$.
The result is immediate if $T_A$ is infinite, so assume $T_A<\infty$.
Call a comparison or a bit-reading operation a query.
Start with an open ball $W_0\subseteq P_*$ and construct nested nonempty open balls $W_0\supseteq W_1\supseteq\cdots$ on which successive query outcomes are fixed.
The invariant is that the first $t$ query outcomes are constant on $W_t$.
Word memory starts from the same contents and evolves identically until the next query, so the execution prefix and its addresses are fixed.
Thus all runs on $W_t$ either reach the same next query or halt along the same remaining trace.
Every numerical value in this prefix is a continuous function on $W_t$, computed by the eAC operations and fixed injected constants.

For a comparison, let $\delta$ be the difference of its operands.
If $\delta$ takes a strictly positive or negative value, continuity supplies a ball on which that sign is fixed.
If $\delta\equiv0$, retain the current ball.
Either choice fixes the comparison outcome.

For a bit-read $\chi(v)$, a constant $v$ already gives a constant word.
Otherwise, connectedness of $W_t$ implies that $v(W_t)$ contains a nondegenerate interval $J$.
The finitely many fibers of $\chi$ cover $\mathbb{R}$ by countably many intervals.
At least one of these intervals, $I$, meets $J$ in an interval with nonempty interior: a countable union of singletons cannot cover $J$.
The set $W_t\cap v^{-1}(\operatorname{int}(I\cap J))$ is nonempty and open, and $\chi(v)$ is constant there.
Choose $W_{t+1}$ to be a ball in it.

After at most $T_A$ queries, the execution is fixed on a nonempty open ball $W$.
Its word values, addresses, and injected constants are fixed there.
Replace each numerical operation by its eAC gate and each copy by a wire.
A constant injection supplies a constant wire, and each output cell designates the wire of its last write, a copied input, or a fixed constant.
Word operations and queries add no numerical gates.
The resulting circuit has size at most $T_A$ and agrees with $f$ on $W$.
Every gate is evaluable throughout $W$, because these are valid executions of $A$.
The regional hypothesis gives $T_A\ge s$.
\end{proof}

The proof requires the final trace to agree with the target on the chosen region.
This permits $P_*$ to be an open piece of a larger domain, as in the ReLU application, while the circuit's continuity comes from its gates.
The interval-fiber condition ensures that numerical reads have a constant outcome on a smaller ball; \Cref{rem:cast-fibers} gives a counterexample for an unrestricted read.

\section{From Local Circuits to Transformer Evaluation}
\label{sec:consequences}

The lifting theorem reduces the transformer application to a regional circuit bound.
It requires a lower bound for every circuit agreeing with the target on a nonempty open set; the known transformer bound is global.
Local polynomial conversion and derivative extraction with deferred substitution of auxiliary variables establish the required regional bound.
A direct dependence argument supplies the quadratic baseline for $\omega=2$.
The key is to recover every head's matrix product from derivatives of the transformer output at arbitrary auxiliary-variable values.
This keeps the extraction inside the region supplied by the machine.

\subsection{Local Polynomial Conversion}
\label{sec:local-polynomial}

The extraction uses \Cref{lem:eac-to-ac}, the local conversion for low-degree polynomials.
For a polynomial map of degree at most two, an eAC of size $s$ agreeing with it on a nonempty open set gives an arithmetic circuit of size $O(s+n)$ computing it everywhere, where $n$ is the number of inputs.
The proof shifts a point of agreement to the origin, runs the formal-power-series construction with the series truncated at degree two, and shifts back.
The output is the sum of the coefficient functions; the polynomial identity theorem extends the equality to all inputs.
The full construction and cost analysis are in the proof of \Cref{lem:eac-to-ac}.

\subsection{Recovering All Heads on an Open Region}
\label{sec:head-products}

We recover all head products on the same open region of agreement in the space of free variables.

We use the affine instance map $\zeta:\mathbb{R}^{D'}\to\mathbb{R}^{D}$ from the construction of \citet[Lemmas~5.2--5.3]{SXYY26}, with $D'=LH(3N^2+N)$ and $D$ the number of token and weight coordinates.
Number the heads across all layers by $k\in[LH]$.
For each head, the free variables are matrices $A_k,B_k,C_k\in\mathbb{R}^{N\times N}$ and a vector $D_k\in\mathbb{R}^{N}$.
The map $\zeta$ places these variables and fixed constants in the token and weight slots so that the score matrix contains $A_kB_k^\top+C_k$.
Write $\Phi^{\mathrm{sm}}:=T\circ\zeta$ and
\[
S_{ki}:=\sum_{j=1}^{N}\exp\bigl((A_kB_k^\top)_{ij}+C_k[i,j]\bigr).
\]
Its output includes the entries
\[
Y_{i,1}=\sum_{k=1}^{LH}\frac{S_{ki}}{1+S_{ki}},
\qquad
Y_{i,j+1}=\sum_{k=1}^{LH}\frac{D_k[j]}{1+S_{ki}}
\quad (i,j\in[N]).
\]
Consider two scalar readouts, $f:=\sum_iY_{i,1}$ and $g:=\sum_iY_{i,i+1}$.
Differentiating $f$ with respect to $C_k[i,j]$ isolates head $k$ in row $i$.
The derivative of $g$ with respect to $D_k[i]$ supplies the corresponding normalization factor:
\[
\frac{\partial f}{\partial C_k[i,j]}
=\frac{\exp\bigl((A_kB_k^\top)_{ij}+C_k[i,j]\bigr)}{(1+S_{ki})^2},
\qquad
\frac{\partial g}{\partial D_k[i]}=\frac{1}{1+S_{ki}}.
\]
Both derivatives are positive.
Their logarithms cancel the softmax normalization, and subtracting $C_k[i,j]$ recovers each product entry:
\begin{equation}
\label{eq:local-extraction}
(A_kB_k^\top)_{ij}
=\ln\frac{\partial f}{\partial C_k[i,j]}
-2\ln\frac{\partial g}{\partial D_k[i]}-C_k[i,j].
\end{equation}
The identity holds at every value of $C_k$.
An open agreement region may be disjoint from the slice where all $C_k=0$.
Keeping these matrices free lets the extraction use that same region.

Let an eAC of size $s$ agree with $\Phi^{\mathrm{sm}}$ on a nonempty open set $U$ contained in its evaluability domain.
Agreement on the open set gives equality of derivatives there.
Only the two scalar readouts are differentiated, regardless of the number of heads.
Extended Baur--Strassen differentiation computes all their first derivatives together with $O(s+D')$ gates.
The derivative circuit remains evaluable on $U$, and positivity makes the logarithms valid.
Appending the logarithms and subtractions recovers all $LH$ products on $U$ with $O(s+LH\cdot N^2)$ gates.

The recovered map is quadratic, so the local polynomial conversion above gives an arithmetic circuit over $\{+,-,\times\}$ of size $O(s+LH\cdot N^2)$ computing every product everywhere.
We can now fix $C_k$ and $D_k$ to constants for every head, leaving $r:=LH$ independent matrix products.
Their standard bilinear rank bound gives $O(s+LH\cdot N^2)\ge LH\cdot N^{\omega}$ (\Cref{thm:mm-lb}).
All conversion constants are independent of $L,H,N$, so
\[
s\ge LH\cdot N^{\omega-o(1)}-O(LH\cdot N^2).
\]
This supplies the regional circuit bound used for the case $\omega>2$.
The full proof is given in \Cref{lem:softmax-local}.

\subsection{A Quadratic Regional Bound}
\label{sec:quadratic-regional}

For $\omega=2$, we prove a quadratic regional bound directly on the original token and attention-weight inputs of $T$.
Lifting transfers this bound without the quadratic cost of constructing the affine instance.

\begin{rst}[\Cref{lem:transformer-quadratic} (Quadratic regional Transformer lower bound)]
Let $T$ be the transformer considered above and let $N\ge2$.
Every eAC $C$ agreeing with $T$ on a nonempty open subset of its original token and attention-weight input space contained in its evaluability domain satisfies
\[
|C|\ge LHN^2-N.
\]
\end{rst}

\begin{proof}[Proof sketch]
On the template of $\zeta$, consider
\[
\vartheta_{kij}:=(W_{Q,k})_{N+1+i,N+j}=C_k[i,j],
\qquad
F(X,W):=\sum_{i=1}^{N}T(X,W)_{i,1},
\]
where $k\in[LH]$, $i,j\in[N]$, the $\vartheta_{kij}$ are distinct original query-weight coordinates, and $F$ is a scalar output readout.
Varying one $C_k[i,j]$ changes only the corresponding $\vartheta_{kij}$.
On this template, differentiation gives
\[
\frac{\partial F}{\partial\vartheta_{kij}}(z_\star)
=\frac{1}{(N+1)^2}\ne0,
\]
where $z_\star$ sets every $A_k,B_k,C_k,D_k$ to zero and retains the template constants.
The map $F$ is real-analytic on the connected original input space $\mathbb{R}^{D}$, since all softmax denominators are positive.
The identity theorem for real-analytic functions implies that each displayed partial derivative is nonzero somewhere in every nonempty open set $U$.
Consequently, an eAC agreeing with $T$ on $U$ must have all $LHN^2$ coordinates as ancestors of the summed readout.
Forming that readout takes $N-1$ additions.
A single-output circuit depending on $M$ distinct inputs needs at least $M-1$ binary gates, where $M=LHN^2$, so
\[
|C|+N-1\ge LHN^2-1,
\qquad |C|\ge LHN^2-N.\qedhere
\]
\end{proof}

\subsection{The Machine Lower Bound}
\label{sec:machine-lower-bound}

\begin{corollary}[restatement of \Cref{icor:branched}]
\label[corollary]{thm:branched}
Suppose $\omega\ge2$.
Let $T$ be the transformer of \Cref{thm:SXYY-large} with softmax attention.
Every numerically-branched Word-RAM algorithm with bit-reading computing $T$ uses time at least
\[
LH \cdot N^{\omega - o(1)}.
\]
\end{corollary}

\begin{proof}
Let an algorithm $\mathcal A$ evaluate $T$ in worst-case time $T_{\mathcal A}$.
If $\omega=2$, the quadratic bound just proved and the lifting theorem, applied directly to $T$ on its original input space, give $T_{\mathcal A}\ge LHN^2-N=\Omega(LHN^2)$.
Now suppose $\omega>2$.
Fix the input shape and compose it with $\zeta$ in the existing numerical memory.
Choose one input slot for each free variable, preload the template constants, and copy repeated variables into their other slots.
This uses $O(LH\cdot N^2)$ operations with fixed addresses, preserving the word size and the numerical interface.
The resulting algorithm computes $\Phi^{\mathrm{sm}}$ on $\mathbb{R}^{D'}$.
The regional bound obtained by matrix-product extraction and \Cref{thm:lifting} give
\[
T_{\mathcal A}+O(LH\cdot N^2)
\ge LH\cdot N^{\omega-o(1)}-O(LH\cdot N^2).
\]
Absorbing the instance-construction cost into the additive term and then into the exponent's $o(1)$ proves the bound.
\end{proof}

\subsection{Other Perceptrons and Matrix Multiplication}
\label{sec:other-targets}

For a GLU activation $\sigma$ with $\sigma(c)\ne0$ at some $c$, fixing the gate to $\sigma(c)$ and scaling the value branch by $1/\sigma(c)$ makes the perceptron the identity (\citealp[Proposition~B.2]{SXYY26}).
The transformer lower bound therefore extends to these GLUs.
For the sigmoid-type activations satisfying \Cref{cor:sigmoid-glu}(b), a regional layer-peeling argument recovers all head products with the same $O(s+LH\cdot N^2)$ extraction cost.
\Cref{cor:sigmoid-glu} gives the activation conditions and full induction.

The bound also holds for ReLU perceptrons whose parameters make every MLP the identity on a common nonempty open region of positive pre-activations.
On that region, the transformer agrees with the identity-MLP construction, so \Cref{thm:lifting} applies directly.
\Cref{cor:relu-mlp,rem:relu-conditions} give the parameter conditions and construct such a region.

Matrix multiplication uses the polynomial-conversion step directly.

\begin{corollary}[Matrix multiplication in numerically-branched Word-RAM, restatement of \Cref{icor:matmul}]
\label[corollary]{cor:matmul}
Suppose $\omega\ge2$.
Every numerically-branched Word-RAM algorithm with bit-reading computing the matrix product $A B$ for $A, B \in \mathbb{R}^{N \times N}$ uses time at least
\[
N^{\omega - o(1)}.
\]
\end{corollary}

\begin{proof}
If $\omega=2$, \Cref{lem:matmul-quadratic} gives the time bound $N^2$ by lifting.
Now suppose $\omega>2$.
Apply \Cref{lem:eac-to-ac} with $d=2$ to the product map on $\mathbb{R}^{2N^2}$.
An eAC of size $s$ agreeing with it on an open set gives an arithmetic circuit of size $O(s+N^2)$ computing it everywhere.
The rank bound above with $r=1$ yields $s\ge N^{\omega-o(1)}-O(N^2)$.
For $\omega>2$, the quadratic term is absorbed into the exponent's $o(1)$.
\Cref{thm:lifting} with $P_*=\mathbb{R}^{2N^2}$ gives the result.
\end{proof}

\Needspace{11\baselineskip}
\section{Conclusion}
\label{sec:conclusion}

Regional circuit hardness gives a general route to lower bounds for machines with numerical branching and admissible bit-reading.
Fixing an execution on an open region turns its numerical operations into a circuit whose size is bounded by the running time.

For the transformer family of \citet{SXYY26}, local derivative extraction recovers all $LH$ matrix products on the region supplied by the machine.
Combined with lifting and the quadratic bound, it preserves the matrix-multiplication exponent and the aggregate dependence on layers and heads for all $\omega\ge2$.
The arithmetic cost of exact evaluation therefore persists under the value-dependent control flow of the numerically-branched Word-RAM model.

\bibliographystyle{plainnat}
\begingroup
\let\url\paperlink

\newpage

\bibliography{refs}

\begin{thebibliography}{36}
\providecommand{\natexlab}[1]{#1}
\providecommand{\url}[1]{\texttt{#1}}
\expandafter\ifx\csname urlstyle\endcsname\relax
  \providecommand{\doi}[1]{doi: #1}\else
  \providecommand{\doi}{doi: \begingroup \urlstyle{rm}\Url}\fi

\bibitem[Allender et~al.(2009)Allender, B{\"u}rgisser, Kjeldgaard-Pedersen, and
  Miltersen]{ABKM09}
Eric Allender, Peter B{\"u}rgisser, Johan Kjeldgaard-Pedersen, and Peter~Bro
  Miltersen.
\newblock On the complexity of numerical analysis.
\newblock \emph{SIAM Journal on Computing}, 38\penalty0 (5):\penalty0
  1987--2006, 2009.
\newblock \doi{10.1137/070697926}.

\bibitem[Alman and Song(2023)]{AS23}
Josh Alman and Zhao Song.
\newblock Fast attention requires bounded entries.
\newblock In \emph{Advances in Neural Information Processing Systems
  (NeurIPS)}, volume~36, pages 63117--63135, 2023.
\newblock \doi{10.52202/075280-2755}.

\bibitem[Alman and Song(2024{\natexlab{a}})]{AS24}
Josh Alman and Zhao Song.
\newblock How to capture higher-order correlations? {G}eneralizing matrix
  softmax attention to {K}ronecker computation.
\newblock In \emph{International Conference on Learning Representations
  (ICLR)}, 2024{\natexlab{a}}.
\newblock URL
  \url{https://proceedings.iclr.cc/paper_files/paper/2024/hash/123fd8a56501194823c8e0dca00733df-Abstract-Conference.html}.

\bibitem[Alman and Song(2024{\natexlab{b}})]{ASg24}
Josh Alman and Zhao Song.
\newblock The fine-grained complexity of gradient computation for training
  large language models.
\newblock In \emph{Advances in Neural Information Processing Systems
  (NeurIPS)}, volume~37, pages 61419--61454, 2024{\natexlab{b}}.
\newblock \doi{10.52202/079017-1963}.

\bibitem[Alman and Yu(2025)]{AY25}
Josh Alman and Hantao Yu.
\newblock Fundamental limitations on subquadratic alternatives to transformers.
\newblock In \emph{International Conference on Learning Representations
  (ICLR)}, 2025.
\newblock URL
  \url{https://proceedings.iclr.cc/paper_files/paper/2025/hash/76012c39b10425b189c38850da053893-Abstract-Conference.html}.

\bibitem[Baur and Strassen(1983)]{BS83}
Walter Baur and Volker Strassen.
\newblock The complexity of partial derivatives.
\newblock \emph{Theoretical Computer Science}, 22\penalty0 (3):\penalty0
  317--330, 1983.
\newblock \doi{10.1016/0304-3975(83)90110-x}.

\bibitem[Ben-Amram and Galil(2001)]{BAG01}
Amir~M. Ben-Amram and Zvi Galil.
\newblock Topological lower bounds on algebraic random access machines.
\newblock \emph{SIAM Journal on Computing}, 31\penalty0 (3):\penalty0 722--761,
  2001.
\newblock \doi{10.1137/S0097539797329397}.

\bibitem[Bini(1980)]{Bin80}
Dario Bini.
\newblock Relations between exact and approximate bilinear algorithms.
  {A}pplications.
\newblock \emph{Calcolo}, 17\penalty0 (1):\penalty0 87--97, 1980.
\newblock \doi{10.1007/bf02575865}.

\bibitem[Bini et~al.(1979)Bini, Capovani, Romani, and Lotti]{BCRL79}
Dario Bini, Milvio Capovani, Francesco Romani, and Grazia Lotti.
\newblock {$O(n^{2.7799})$} complexity for {$n \times n$} approximate matrix
  multiplication.
\newblock \emph{Information Processing Letters}, 8\penalty0 (5):\penalty0
  234--235, 1979.
\newblock \doi{10.1016/0020-0190(79)90113-3}.

\bibitem[Blum et~al.(1989)Blum, Shub, and Smale]{BSS89}
Lenore Blum, Mike Shub, and Steve Smale.
\newblock On a theory of computation and complexity over the real numbers:
  {NP}-completeness, recursive functions and universal machines.
\newblock \emph{Bulletin of the American Mathematical Society}, 21\penalty0
  (1):\penalty0 1--46, 1989.
\newblock \doi{10.1090/S0273-0979-1989-15750-9}.

\bibitem[Bshouty et~al.(1992)Bshouty, Mansour, Schieber, and Tiwari]{BMST92}
Nader~H. Bshouty, Yishay Mansour, Baruch Schieber, and Prasoon Tiwari.
\newblock Fast exponentiation using the truncation operation.
\newblock \emph{Computational Complexity}, 2\penalty0 (3):\penalty0 244--255,
  1992.
\newblock \doi{10.1007/bf01272076}.

\bibitem[B{\"u}rgisser(2001)]{Bur01}
Peter B{\"u}rgisser.
\newblock On implications between {P}-{NP}-hypotheses: Decision versus
  computation in algebraic complexity.
\newblock In \emph{Mathematical Foundations of Computer Science (MFCS)}, volume
  2136 of \emph{Lecture Notes in Computer Science}, pages 3--17, 2001.
\newblock \doi{10.1007/3-540-44683-4_2}.

\bibitem[B{\"u}rgisser et~al.(1997)B{\"u}rgisser, Clausen, and
  Shokrollahi]{BCS97}
Peter B{\"u}rgisser, Michael Clausen, and M.~Amin Shokrollahi.
\newblock \emph{Algebraic Complexity Theory}, volume 315 of \emph{Grundlehren
  der mathematischen Wissenschaften}.
\newblock Springer, 1997.
\newblock \doi{10.1007/978-3-662-03338-8}.

\bibitem[Castro et~al.(2003)Castro, Giusti, Heintz, Matera, and Pardo]{CGHMP03}
David Castro, Marc Giusti, Joos Heintz, Guillermo Matera, and Luis~M. Pardo.
\newblock The hardness of polynomial equation solving.
\newblock \emph{Foundations of Computational Mathematics}, 3\penalty0
  (4):\penalty0 347--420, 2003.
\newblock \doi{10.1007/s10208-002-0065-7}.

\bibitem[Drineas et~al.(2006)Drineas, Kannan, and Mahoney]{DKM06}
Petros Drineas, Ravi Kannan, and Michael~W. Mahoney.
\newblock Fast {M}onte {C}arlo algorithms for matrices {I}: {A}pproximating
  matrix multiplication.
\newblock \emph{SIAM Journal on Computing}, 36\penalty0 (1):\penalty0 132--157,
  2006.
\newblock \doi{10.1137/s0097539704442684}.

\bibitem[Duman~Keles et~al.(2023)Duman~Keles, Wijewardena, and Hegde]{KWH23}
Feyza Duman~Keles, Pruthuvi~Mahesakya Wijewardena, and Chinmay Hegde.
\newblock On the computational complexity of self-attention.
\newblock In \emph{Proceedings of the 34th International Conference on
  Algorithmic Learning Theory (ALT)}, volume 201 of \emph{Proceedings of
  Machine Learning Research}, pages 597--619, 2023.
\newblock URL \url{https://proceedings.mlr.press/v201/duman-keles23a.html}.

\bibitem[Erickson et~al.(2024)Erickson, van~der Hoog, and Miltzow]{EHM24}
Jeff Erickson, Ivor van~der Hoog, and Tillmann Miltzow.
\newblock Smoothing the gap between {NP} and $\exists \mathbb{R}$.
\newblock \emph{SIAM Journal on Computing}, 53\penalty0 (6):\penalty0
  FOCS20--102--FOCS20--138, 2024.
\newblock \doi{10.1137/20M1385287}.
\newblock Conference version in FOCS 2020; published online in 2022.

\bibitem[Fournier and Koiran(1998)]{FK98}
Herv\'e Fournier and Pascal Koiran.
\newblock Are lower bounds easier over the reals?
\newblock In \emph{Proceedings of the 30th Annual ACM Symposium on Theory of
  Computing (STOC)}, pages 507--513, 1998.
\newblock \doi{10.1145/276698.276864}.

\bibitem[Frandsen et~al.(2001)Frandsen, Hansen, and Miltersen]{FHM01}
Gudmund~Skovbjerg Frandsen, Johan~P. Hansen, and Peter~Bro Miltersen.
\newblock Lower bounds for dynamic algebraic problems.
\newblock \emph{Information and Computation}, 171\penalty0 (2):\penalty0
  333--349, 2001.
\newblock \doi{10.1006/inco.2001.3046}.

\bibitem[Gupta et~al.(2026)Gupta, Huang, Saha, Xu, and Ye]{GHSXY26}
Shreya Gupta, Boyang Huang, Barna Saha, Yinzhan Xu, and Christopher Ye.
\newblock Subquadratic algorithms and hardness for attention with any
  temperature.
\newblock In \emph{International Conference on Learning Representations
  (ICLR)}, 2026.
\newblock URL
  \url{https://proceedings.iclr.cc/paper_files/paper/2026/hash/8a01099096c85890b1d1aff3c6b4ea56-Abstract-Conference.html}.

\bibitem[Hao et~al.(2022)Hao, Angluin, and Frank]{HAF22}
Yiding Hao, Dana Angluin, and Robert Frank.
\newblock Formal language recognition by hard attention transformers:
  Perspectives from circuit complexity.
\newblock \emph{Transactions of the Association for Computational Linguistics},
  10:\penalty0 800--810, 2022.
\newblock \doi{10.1162/tacl_a_00490}.

\bibitem[Hartmanis and Simon(1974)]{HS74}
Juris Hartmanis and Janos Simon.
\newblock On the power of multiplication in random access machines.
\newblock In \emph{Proceedings of the 15th Annual Symposium on Switching and
  Automata Theory (SWAT)}, pages 13--23, 1974.
\newblock \doi{10.1109/swat.1974.20}.

\bibitem[Koiran(2000)]{Koi00}
Pascal Koiran.
\newblock Circuits versus trees in algebraic complexity.
\newblock In \emph{Proceedings of the 17th Annual Symposium on Theoretical
  Aspects of Computer Science (STACS)}, volume 1770 of \emph{Lecture Notes in
  Computer Science}, pages 35--52, 2000.
\newblock \doi{10.1007/3-540-46541-3_3}.

\bibitem[Krantz and Parks(2002)]{KP02}
Steven~G. Krantz and Harold~R. Parks.
\newblock \emph{A Primer of Real Analytic Functions}.
\newblock Birkh\"auser, 2nd edition, 2002.
\newblock \doi{10.1007/978-0-8176-8134-0}.

\bibitem[Landsberg and Micha{\l}ek(2018)]{LM18}
Joseph~M. Landsberg and Mateusz Micha{\l}ek.
\newblock A {$2n^2 - \log_2(n) - 1$} lower bound for the border rank of matrix
  multiplication.
\newblock \emph{International Mathematics Research Notices}, 2018\penalty0
  (15):\penalty0 4722--4733, 2018.
\newblock \doi{10.1093/imrn/rnx025}.

\bibitem[Li et~al.(2024)Li, Liu, Zhou, and Ma]{Li2024Chain}
Zhiyuan Li, Hong Liu, Denny Zhou, and Tengyu Ma.
\newblock Chain of thought empowers transformers to solve inherently serial
  problems.
\newblock In \emph{The Twelfth International Conference on Learning
  Representations}, 2024.
\newblock URL
  \url{https://proceedings.iclr.cc/paper_files/paper/2024/hash/3309b4112c9f04a993f2bbdd0274bba1-Abstract-Conference.html}.

\bibitem[Mansour et~al.(1991)Mansour, Schieber, and Tiwari]{MST91}
Yishay Mansour, Baruch Schieber, and Prasoon Tiwari.
\newblock Lower bounds for computations with the floor operation.
\newblock \emph{SIAM Journal on Computing}, 20\penalty0 (2):\penalty0 315--327,
  1991.
\newblock \doi{10.1137/0220020}.

\bibitem[Merrill and Sabharwal(2023)]{MS23}
William Merrill and Ashish Sabharwal.
\newblock The parallelism tradeoff: Limitations of log-precision transformers.
\newblock \emph{Transactions of the Association for Computational Linguistics},
  11:\penalty0 531--545, 2023.
\newblock \doi{10.1162/tacl_a_00562}.

\bibitem[Meyer auf~der Heide and Rollik(1981)]{MR81}
Friedhelm Meyer auf~der Heide and Anton Rollik.
\newblock Random access machines and straight-line programs.
\newblock In \emph{Fundamentals of Computation Theory (FCT)}, volume 117 of
  \emph{Lecture Notes in Computer Science}, pages 259--264, 1981.
\newblock \doi{10.1007/3-540-10854-8_29}.

\bibitem[Saha et~al.(2026)Saha, Xu, Ye, and Yu]{SXYY26}
Barna Saha, Yinzhan Xu, Christopher Ye, and Hantao Yu.
\newblock On the computational hardness of transformers.
\newblock In \emph{Proceedings of the 58th Annual ACM Symposium on Theory of
  Computing (STOC)}, pages 1073--1084, 2026.
\newblock \doi{10.1145/3798129.3800819}.
\newblock Full version at
  \href{https://arxiv.org/abs/2603.11332}{arXiv:2603.11332}.

\bibitem[Sch{\"o}nhage(1981)]{Sch81}
Arnold Sch{\"o}nhage.
\newblock Partial and total matrix multiplication.
\newblock \emph{SIAM Journal on Computing}, 10\penalty0 (3):\penalty0 434--455,
  1981.
\newblock \doi{10.1137/0210032}.

\bibitem[Shamos and Yuval(1976)]{SY76}
Michael~Ian Shamos and Gideon Yuval.
\newblock Lower bounds from complex function theory.
\newblock In \emph{Proceedings of the 17th Annual Symposium on Foundations of
  Computer Science (FOCS)}, pages 268--273, 1976.
\newblock \doi{10.1109/sfcs.1976.19}.

\bibitem[Strassen(1973{\natexlab{a}})]{Str73}
Volker Strassen.
\newblock Vermeidung von {D}ivisionen.
\newblock \emph{Journal f\"ur die reine und angewandte Mathematik},
  264:\penalty0 184--202, 1973{\natexlab{a}}.
\newblock \doi{10.1515/crll.1973.264.184}.

\bibitem[Strassen(1973{\natexlab{b}})]{Str73b}
Volker Strassen.
\newblock Berechnung und {P}rogramm. {II}.
\newblock \emph{Acta Informatica}, 2\penalty0 (1):\penalty0 64--79,
  1973{\natexlab{b}}.
\newblock \doi{10.1007/BF00571464}.

\bibitem[Strobl et~al.(2024)Strobl, Merrill, Weiss, Chiang, and
  Angluin]{SMWCA24}
Lena Strobl, William Merrill, Gail Weiss, David Chiang, and Dana Angluin.
\newblock What formal languages can transformers express? {A} survey.
\newblock \emph{Transactions of the Association for Computational Linguistics},
  12:\penalty0 543--561, 2024.
\newblock \doi{10.1162/tacl_a_00663}.

\bibitem[Vaswani et~al.(2017)Vaswani, Shazeer, Parmar, Uszkoreit, Jones, Gomez,
  Kaiser, and Polosukhin]{VSP17}
Ashish Vaswani, Noam Shazeer, Niki Parmar, Jakob Uszkoreit, Llion Jones,
  Aidan~N. Gomez, \L{}ukasz Kaiser, and Illia Polosukhin.
\newblock Attention is all you need.
\newblock In \emph{Advances in Neural Information Processing Systems
  (NeurIPS)}, volume~30, pages 5998--6008, 2017.
\newblock URL
  \url{https://papers.nips.cc/paper/7181-attention-is-all-you-need}.

\end{thebibliography}
\endgroup

\clearpage

\appendix
\crefalias{section}{appendix}

\section{Imported Results}
\label{sec:app-imported}

This appendix collects the results we import, in the form in which we use them.

\begin{theorem}[{Extended Baur--Strassen; after \citet{BS83}, cf.\ \citet[Theorem~4.4]{SXYY26}}]
\label[theorem]{thm:baur-strassen}
Let $C$ be an eAC of size $s$ on $n$ inputs with a single designated output, and let $F$ be the function it defines on its evaluability domain $V$.
Then there is an eAC of size $O(s + n)$ whose evaluability domain contains $V$.
On $V$ it computes $F$ together with all $n$ first-order partial derivatives $\partial F / \partial x_1, \ldots, \partial F / \partial x_n$.
\end{theorem}

The classical Baur--Strassen theorem~\citep{BS83} bounds the \emph{nonscalar} complexity of $F$ together with all $n$ of its first-order partials by $3 L(F)$, where $L(F)$ is the nonscalar complexity of $F$ alone, the least number of multiplications and divisions, other than by constants, in a circuit computing $F$.
Its proof transforms the circuit by reverse-mode differentiation, and the same transformation gives an absolute constant when every operation is charged, which is the measure we use.
The extension to eACs with $\exp, \ln$ gates, with the differentiation rules $\partial \exp(g) = \exp(g)\partial g$ and $\partial \ln(g) = \partial g / g$, is \citet[Theorem~4.4]{SXYY26}, whose proof charges every gate and obtains the constant $5$.

Theorem~4.4 of \citet{SXYY26} is stated for a globally defined $F$ and delivers the partial derivatives alone.
\Cref{thm:baur-strassen} retains $F$ together with its partials throughout the original circuit's evaluability domain.
This local form follows from the same reverse-mode construction, detailed below.

The local form follows because reverse-mode differentiation is syntactic.
The derivative circuit keeps the gates of $C$ and adds gates that compute one number per wire, the adjoint of that wire.
The adjoints are updated while the gates of $C$ are processed from last to first.
Write $\bar u$ for the adjoint of a wire $u$.
Before any gate is processed, $\bar u$ is the constant $1$ at the designated output and the constant $0$ at every other wire.
Processing a gate $g$ adds terms to the adjoint of each of its operands, named $a$ and $b$ below, according to the operation of $g$:
\begin{itemize}
\item a gate $g = a \pm b$ adds $\bar g$ to $\bar a$ and $\pm \bar g$ to $\bar b$;
\item a gate $g = a \times b$ adds $\bar g \times b$ to $\bar a$ and $\bar g \times a$ to $\bar b$;
\item a gate $g = a / b$ adds $\bar g / b$ to $\bar a$ and subtracts $(\bar g \times g) / b$ from $\bar b$, where the second rule uses $\partial g / \partial b = -a / b^2 = -g / b$;
\item a gate $g = \exp(a)$ adds $\bar g \times g$ to $\bar a$, since $\exp' = \exp$;
\item a gate $g = \ln(a)$ adds $\bar g / a$ to $\bar a$.
\end{itemize}
An operand that is a constant receives no adjoint.

Every gate is a real-analytic function of the inputs on the open set $V$, so the chain rule applies there.
By induction over the processed gates, each final adjoint $\bar x_i$ therefore equals $\partial F / \partial x_i$ on $V$.
An input that no gate reads keeps its initial adjoint, the constant $1$ if it is the designated output and $0$ otherwise.
That constant is its partial derivative, and it is designated at no gate.

It remains to bound the size of the derivative circuit and to check its evaluability domain.
The derivative circuit keeps the original gates, so it also computes $F$.
Each original gate contributes at most five new gates, so the derivative circuit has size at most $6 s$.
Every division it performs is by the denominator $b$ of an original $/$ gate or by the argument $a$ of an original $\ln$ gate.
On $V$ the first is nonzero and the second is positive, so the derivative circuit's evaluability domain contains $V$.
The transformation introduces no new $\exp$ or $\ln$ gate.

\begin{theorem}[{Matrix-multiplication lower bound; \citet[Lemma~4.5]{SXYY26}, after \citet{Sch81}}]
\label[theorem]{thm:mm-lb}
Let $\omega$ be the matrix-multiplication exponent.
For $A, B \in \mathbb{R}^{N \times N}$ with distinct indeterminate entries, every arithmetic circuit over $\{+, -, \times\}$ (with scalar constants) computing all $N^2$ entries of the product $AB$ has size at least $N^{\omega - o(1)}$.
More generally, for every $r \ge 1$, computing $r$ independent such products, over pairwise disjoint sets of indeterminates, requires size at least $r \cdot N^{\omega - o(1)}$, where the $o(1)$ does not depend on $r$.
The source's bound also allows division gates.
\end{theorem}

The error term is uniform in $r$, as follows from three facts used in the proof.
The \emph{rank} of a bilinear map is the least number of products of a linear form in the first matrix's entries with one in the second's from which every output is a linear combination, and its \emph{asymptotic rank} is the limit of the $m$-th root of the rank of its $m$-th tensor power.
First, the rank of the $r$ products is at most twice the size of a circuit computing them, a bound the source attributes to \citet{Str73}.
Second, the asymptotic rank of the $r$ products is at most their rank.
Third, by the asymptotic sum inequality of \citet{Sch81}, the asymptotic rank is at least $r \cdot N^{\omega}$.
Together they give size at least $r \cdot N^{\omega} / 2$ for all $r$ and $N$.

The last imported result passes from agreement on an open set to agreement everywhere.

\begin{theorem}[Identity theorem for real-analytic functions; see e.g.\ \citet{KP02}]
\label[theorem]{thm:identity}
Let $\Omega \subseteq \mathbb{R}^n$ be open and connected and let $g, h : \Omega \to \mathbb{R}$ be real-analytic.
If $g = h$ on a nonempty open subset of $\Omega$, then $g = h$ on all of $\Omega$.
\end{theorem}

\section{\texorpdfstring{Proofs for \Cref{sec:lifting}}{Proofs for Section 3}}
\label{sec:app-lifting}

This appendix proves the results of \Cref{sec:lifting}, beginning with the theorem.

\begin{rst}[\Cref{thm:lifting} (Numerically-branched Word-RAM Lifting)]
Let $P_* \subseteq \mathbb{R}^D$ be a nonempty open subset, let $f$ be a function defined at least on $P_*$ with values in $\mathbb{R}^k$, and let $s > 0$.
Suppose that every eAC $C$ satisfying
\begin{itemize}
\item the evaluability domain of $C$ contains a nonempty open subset $U \subseteq P_*$, and
\item $C(z) = f(z)$ for every $z \in U$,
\end{itemize}
has size $|C| \geq s$.
Then every numerically-branched Word-RAM algorithm with bit-reading (\Cref{def:cast}) computing $f$ on $P_*$ (halting and outputting $f(z)$ on every input $z \in P_*$, with behavior elsewhere unconstrained) has worst-case time at least $s$.
\end{rst}

\begin{proof}[Proof of \Cref{thm:lifting}]
Let $A$ be a numerically-branched Word-RAM algorithm with bit-reading computing $f$ on $P_*$ with worst-case time $T_A$ over inputs in $P_*$.
If $T_A$ is infinite there is nothing to prove, so assume that it is finite.
Step~1 proves the theorem for an $A$ that performs neither bit-reading nor constant injection; this case carries the construction in its simplest form.
Then Step~2 proves the theorem as stated, reusing that construction and adding one case to it.

\emph{Step 1. Comparisons only.} Suppose for this step that $A$ performs neither bit-reading nor constant injection, that is, $A$ is an algorithm of \Cref{def:branched}.
We locate a nonempty open set $W \subseteq P_*$ on which the sequence of comparison outcomes of $A$ is constant, and then apply the hypothesis to the trace of $A$ on $W$.
All regions in the construction lie inside $P_*$, where every execution is valid.

We construct $W$ by shrinking: it is the last set of a sequence $W_0 \supseteq W_1 \supseteq \cdots$ of nonempty open sets, with one step for each comparison.
Set $W_0 := P_*$.
Suppose the nonempty open set $W_t \subseteq P_*$ has been constructed so that all executions of $A$ on inputs in $W_t$ agree in their first $t$ comparison outcomes.
Then they agree in their entire operation sequence up to the $(t + 1)$st comparison, for the following reason.
By \Cref{def:branched}(ii)--(iii), control flow, and every address used by an indexed access, depends only on word cells.
Word memory evolves identically on $W_t$ up to that point, for two reasons.
It is initialized from the input shape, which is the same for every input in $P_* \subseteq \mathbb{R}^D$.
By \Cref{def:branched}(ii)--(iii), it is written only by word operations and by comparison outcomes, and the first $t$ of those outcomes agree.
In particular, either every execution on $W_t$ performs a $(t + 1)$st comparison or none does.
If none does, stop and set $W := W_t$.

Otherwise let $v_1$ and $v_2$ be the two numerical values compared at the $(t + 1)$st comparison, and let $\delta := v_1 - v_2$ be their difference.
Along the common trace prefix, $\delta$ is a fixed composition of gates from $\{+, -, \times, /, \exp, \ln\}$ applied to the input.
Every operation in the prefix executes successfully on all of $W_t$, because the executions are actual runs of $A$, which does not crash on the inputs where it computes $f$.
Hence $\delta$ is real-analytic, and in particular continuous, on $W_t$; only its continuity is used below.

The sets $\{z \in W_t : \delta(z) < 0\}$ and $\{z \in W_t : \delta(z) > 0\}$ are open because $\delta$ is continuous.
There are three cases.
If the first set is nonempty, take it as $W_{t + 1}$.
If the first set is empty and the second is nonempty, take the second as $W_{t + 1}$.
Otherwise $\delta \equiv 0$ on $W_t$, so the outcome is the same at every input, and we set $W_{t + 1} := W_t$.
In every case $W_{t + 1}$ is a nonempty open subset of $P_*$ on which the first $t + 1$ outcomes are constant.
Indeed, the $(t + 1)$st comparison tests one of $v_1 < v_2$, $v_1 \le v_2$ and $v_1 = v_2$.
Its outcome is therefore a function of the sign of the difference $\delta$, and that sign is constant on $W_{t + 1}$.
Since every execution halts within $T_A$ operations, the construction stops with $W := W_t$ for some $t \le T_A$.

On $W$ the trace of $A$ is a fixed sequence of at most $T_A$ operations, with fixed read and write addresses.
By \Cref{def:branched}, its numerical operations therefore form an eAC $C_W$ of size at most $T_A$.
The construction is that of Step~1 in the proof of \Cref{thm:oblivious}, with its fixed addresses supplied by the shrinking rather than by obliviousness.
That construction uses three facts, and each holds here.
The operation sequence and the read and write addresses are fixed.
Every write to a numerical cell other than a copy is a gate of the eAC alphabet (\Cref{def:branched}(i)).
And the numerical cells obey the conventions of \Cref{def:branched}(iv).
A comparison writes only a word cell, so, like a word operation, it contributes no gate.
Each numerical operation becomes one gate, whose operands are the wires of the cells it reads.

The circuit $C_W$ meets both conditions of the hypothesis with $U := W$.
The evaluability domain of $C_W$ contains $W$, because every run on $W$ is valid.
And $C_W(z) = f(z)$ for every $z \in W$, because when the fixed trace halts, each output cell holds a fixed designated wire of $C_W$.
That wire is one of three things.
If the result of a gate last reached the cell, directly or through copies, the wire is that gate.
If an input or a constant last reached the cell through copies, the wire is that input or constant.
If the trace never writes the cell, the wire is the constant the cell holds initially by \Cref{def:branched}(iv).
\Cref{def:eac} lets an input or a constant be designated at no gate.
The hypothesis applied with $U := W$ gives $|C_W| \ge s$, hence $T_A \ge s$.

\emph{Step 2. Bit-reading.} Now let $A$ be arbitrary again.
We extend the shrinking construction of Step~1 to the bit-reading and constant-injection operations.
Call a comparison or a bit-reading operation a \emph{query}.
Start from a ball $W_0 \subseteq P_*$ and maintain the invariant that $W_t$ is a nonempty open \emph{ball} on which the outcomes of the first $t$ queries are constant (shrinking any nonempty open set to a ball inside it is harmless).
The invariant asks for a ball because the bit-reading case below uses the connectedness of $W_t$.

As in Step~1, all executions on $W_t$ agree in their operation sequence and addresses up to the $(t + 1)$st query.
The reason is the same: word memory is now written by word operations and by the outcomes of queries, and the first $t$ of those outcomes are constant on $W_t$.
So either every execution on $W_t$ reaches a $(t + 1)$st query, the same one and reading the same cells, or none does.
If none does, stop and set $W := W_t$.
A comparison is handled exactly as before, with $\delta$ now a fixed composition of gates applied to the input and to the values injected so far.
Those values are the same at every input of $W_t$, so $\delta$ is still analytic there.
For this comparison, the rule of Step~1 yields a nonempty open set, and $W_{t + 1}$ is taken to be a ball inside that set.

At a bit-reading step, let $v$ be the value read and $\chi$ the function the step applies to it (\Cref{def:cast}).
Along the common trace prefix, $v$ is a real-analytic function on $W_t$, and in particular a continuous one.
If $v$ is constant on $W_t$, the written word is constant, and we set $W_{t + 1} := W_t$.
Otherwise the image $v(W_t)$ contains two distinct points.
This image is the continuous image of the connected ball $W_t$, so it is a connected subset of $\mathbb{R}$.
Hence it contains the nondegenerate interval $J$ between those two points.

The codomain of $\chi$ is finite, so $\chi$ has finitely many fibers, and each fiber is a countable union of intervals.
So $\mathbb{R}$ is covered by countably many intervals, on each of which $\chi$ is constant.
The interval $J$ is uncountable, and it is the union of its intersections with these countably many intervals, so one of these intervals, call it $I$, meets $J$ in uncountably many points.
Then $J \cap I$ is an interval with more than one point, so its interior is a nonempty open interval, and $\chi$ is constant on it.
The set $W_t \cap v^{-1}(\operatorname{int}(J \cap I))$ is open because $v$ is continuous, and nonempty because $J \subseteq v(W_t)$.
Let $W_{t + 1}$ be a ball inside it, as the invariant requires.
On $W_{t + 1}$ the value $v$ lies in $\operatorname{int}(J \cap I)$, where $\chi$ is constant, so the written word is constant.

Constant-injection operations write reals determined by word cells, which are constant on the current region, so they inject fixed real constants.
Since every execution halts within $T_A$ operations, the construction stops after at most $T_A$ queries, with a final ball $W$.

On the final region $W$, every word value arising during execution, including every bit-reading output, is a fixed constant, so the control flow, the operation sequence, and all injected constants are fixed.
The numerical operations of the trace therefore again form an eAC of size at most $T_A$ that agrees with $f$ on $W$.
Bit-reading contributes no numerical gate, and injected constants are eAC constants.
Each output cell designates the value it holds when the trace halts: a wire as listed at the end of Step~1, or an injected constant that reached it directly or through copies.
As in Step~1, every gate of that trace executes successfully at every point of $W$, so the evaluability domain of that eAC contains $W$.
The hypothesis applied with $U := W$ completes the proof.
\end{proof}

\subsection{Oblivious Arithmetic Algorithms}
\label{sec:oblivious}

For an algorithm whose operation sequence is fixed by its input shape, the circuit is obtained directly from its trace.

\begin{definition}[Oblivious arithmetic Word-RAM]
\label[definition]{def:oblivious}
A Word-RAM algorithm is \emph{oblivious arithmetic} if two conditions hold.
(i) Every operation that writes a numerical cell, other than a copy between numerical cells, takes operands from numerical cells or real constants and comes from $\{+, -, \times, /, \exp, \ln\}$.
(ii) The sequence of operations it executes on a given input depends only on the input shape, and not on the values of numerical cells.
In addition, the following conventions apply.
Word cells, which hold $w$-bit words, and numerical cells, which hold real numbers, occupy separately addressed memories, and the real input occupies numerical cells.
The initial contents of word memory depend only on the input shape.
Control flow, and every address at which a cell is read or written, depend on word cells alone.
No operation reads a numerical cell and writes a word cell, so in particular the algorithm performs no comparison between real values.
Every numerical cell the algorithm reads, the output cells included, is an input coordinate, the output of an earlier numerical operation, or a real constant fixed by the input shape.
No numerical cell other than the input cells is preloaded with an input-dependent value.
The output coordinates are read, when the algorithm halts, from a designated output region of numerical cells disjoint from the cells holding the input.
Division by zero and the logarithm of a nonpositive argument are undefined, so an execution attempting one is not a valid run.
The other conventions are repeated in \Cref{def:branched}, which admits comparisons and so relaxes both clause~(ii) and the convention that no operation reads a numerical cell and writes a word cell.
\end{definition}

\begin{proposition}[Oblivious arithmetic Word-RAM bound]
\label[proposition]{thm:oblivious}
Suppose $\omega\ge2$.
Let $T$ be the transformer of \Cref{thm:SXYY-large}.
Every oblivious arithmetic Word-RAM algorithm that computes $T$ uses time at least
\[
LH \cdot N^{\omega - o(1)}.
\]
\end{proposition}

\begin{proof}[Proof of \Cref{thm:oblivious}]
Let $A$ be an oblivious arithmetic Word-RAM algorithm computing $T$.
We read the trace of $A$ as an eAC computing $T$ and apply the eAC lower bounds of \Cref{thm:SXYY-large,lem:transformer-quadratic} to it.
Fix the input shape: input length $N + 1$, embedding dimension $2 N + 3$, and $L$ layers of $H$ heads each.
By \Cref{def:oblivious}, the sequence of operations $A$ executes depends only on this shape, not on the values of numerical cells.
Hence the trace of $A$ on every input of this shape is a fixed sequence of operations
\[
\mathcal{S}  =  \mathcal{S}_1, \mathcal{S}_2, \dots, \mathcal{S}_{T_A},
\]
where $T_A$ is the running time of $A$ on inputs of the fixed shape.

\emph{Step 1. The trace gives rise to an eAC.} Split the operations of $\mathcal{S}$ into three kinds.
The \emph{word operations} act only on word cells.
The copies act between numerical cells.
The \emph{numerical operations} act on numerical cells via gates from the alphabet $\{+, -, \times, /, \exp, \ln\}$.
Every operation that writes a cell is of one of these kinds, for two reasons.
By \Cref{def:oblivious}(i), every operation that writes a numerical cell is a numerical operation or a copy between numerical cells.
By the convention of \Cref{def:oblivious} that no operation reads a numerical cell and writes a word cell, every operation that writes a word cell is a word operation.
An operation that writes no cell, such as a jump, contributes no value.
Copies are treated in the construction below.
Let
\[
\mathcal{S}_{i_1}, \mathcal{S}_{i_2}, \dots, \mathcal{S}_{i_{s_A}}
\]
be the subsequence of numerical operations, listed in the order they appear in $\mathcal{S}$, where $s_A$ is their number.

We construct an eAC $C_A$ of size $s_A$ as follows.
The inputs of $C_A$ are the initial values of the numerical cells holding the input (the entries of the token matrix $X$ and the entries of the weights $W$).
The $k$-th gate of $C_A$ corresponds to the operation $\mathcal{S}_{i_k}$:
\begin{itemize}
\item Its gate type is the operation performed by $\mathcal{S}_{i_k}$ (one of $+, -, \times, /, \exp, \ln$).
\item Its operands are determined by which numerical cells $\mathcal{S}_{i_k}$ reads from and which real constants it takes.
Each such read reaches its value directly or through a chain of copies between numerical cells, and copies contribute no gate.
The value read is one of three things.
(i)~It is an initial numerical input, that is, an input wire of $C_A$.
(ii)~It is the output of an earlier numerical operation $\mathcal{S}_{i_j}$ with $j < k$, that is, an earlier gate of $C_A$.
(iii)~It is a real constant hard-coded into $A$ or preloaded in numerical memory by the input shape, that is, a constant of $C_A$.
\end{itemize}

For each output cell, the designated wire of $C_A$ is the value the cell holds when $A$ halts.
That wire is one of three things.
If the result of a numerical operation last reached the cell, directly or through a chain of copies, the wire is the gate of that operation.
If an input wire or a constant last reached the cell through copies, the wire is that input or constant.
If $A$ never writes the cell, the wire is its initial content, which by \Cref{def:oblivious} is a real constant fixed by the input shape.
\Cref{def:eac} permits an input or a constant to be designated, at no gate.

By \Cref{def:oblivious}(ii) and the addressing argument below, the cells that $\mathcal{S}_{i_k}$ reads and writes are determined by the input shape, and not by intermediate numerical values.
This determination covers operands addressed through word cells.
Word memory is initialized from the shape.
By the convention of \Cref{def:oblivious} that no operation reads a numerical cell and writes a word cell, word memory is never written from a numerical cell.
So every address is itself a function of the shape.
This fixed addressing is what makes the $k$-th gate of $C_A$ well defined: an eAC gate's operands are part of the fixed circuit structure, not a function of intermediate values.

Write $T_W(X)$ for the output of $T$ on the token matrix $X$ with weights $W$.
Since $A$ computes $T$ correctly, $C_A(X, W) = T_W(X)$ for every numerical input $(X, W)$ in the domain of $T$.
The evaluability domain of $C_A$ contains every input of this shape, because a valid run of $A$ divides by no zero and takes the logarithm of no nonpositive argument.
Hence $C_A$ is an eAC of size $s_A$ computing $T$ in the sense of \Cref{def:eac}.

\emph{Step 2. Applying the eAC lower bound.} By \Cref{thm:SXYY-large}, every eAC computing $T$ has size at least $LH \cdot N^{\omega - o(1)}$ when $\omega>2$.
For $\omega=2$, \Cref{lem:transformer-quadratic} gives $s_A\ge LHN^2-N=\Omega(LHN^2)$.
Since the $s_A$ numerical operations are among the $T_A$ operations of the trace, $T_A \ge s_A$, and we conclude
\[
T_A  \ge  LH \cdot N^{\omega - o(1)}.
\qedhere
\]
\end{proof}

The model of \Cref{def:branched} has no rounding.
\begin{remark}[The interval-fiber condition]
\label[remark]{rem:cast-fibers}
The condition that every fiber of $\chi$ be a countable union of intervals cannot be dropped from \Cref{def:cast}.
Take $\chi := \mathbf{1}_{\mathbb{Q}}$, whose fiber over $0$ is the set of irrationals.
That set has uncountably many connected components, each a single point, whereas a countable union of intervals has countably many.
Indeed, each component of a countable union of intervals contains one of the intervals, and distinct components contain distinct ones.
An eAC is continuous on its evaluability domain, so no eAC agrees with $\mathbf{1}_{\mathbb{Q}}$ on a nonempty open subset of $\mathbb{R}$, and the hypothesis of \Cref{thm:lifting} holds for $f = \mathbf{1}_{\mathbb{Q}}$, $P_* = \mathbb{R}$ and every $s > 0$.
Yet one read of this $\chi$ followed by one constant injection computes $f$ exactly, in $O(1)$ operations.
\end{remark}

The next proposition shows that an algorithm whose arithmetic rounds every result into a finite set cannot compute the transformer exactly on any ball.

\begin{proposition}[Finite precision computes finitely many values]
\label[proposition]{prop:finite-precision}
Consider the variant of a numerically-branched Word-RAM algorithm with bit-reading in which each numerical operation of \Cref{def:branched}(i), that is, each of $+, -, \times, /, \exp, \ln$, returns a value in a finite set $F \subset \mathbb{R}$.
For instance, each operation may return its exact result rounded to an element of $F$.
The set $F$ is fixed for each input shape.
Call such an algorithm \emph{finite-precision}.
The finite $w$-bit floating-point numbers are an example of such a set $F$.
Copies between numerical cells, bit-reading operations (\Cref{def:cast}), constant injections, word operations, and comparisons are unrestricted.

Then, at every input, each coordinate of a function computed by a finite-precision algorithm is an element of $F$, an input coordinate, or one of finitely many real constants.
Those constants are fixed by the algorithm and the input shape, and we call this three-case description the \emph{trichotomy}.
Let $d$ be the number of input coordinates and let $B \subseteq \mathbb{R}^{d}$ be an open ball.
Let $g$ be a continuous target with a coordinate that, on every subball of $B$, is nonconstant and is not equal to any single input coordinate.
For such a target, no finite-precision algorithm computes $g$ exactly on $B$.
The softmax transformer of \Cref{thm:SXYY-large}, as a map of the token matrix and the weights, meets the hypothesis on $g$ for every ball $B$: it has a coordinate that is, on every subball, nonconstant and equal to no single input coordinate.
\end{proposition}

\begin{proof}[Proof of \Cref{prop:finite-precision}]
We first prove the trichotomy, then derive the consequence by a covering argument, and finally check that the softmax transformer is a target of the kind the consequence covers.

Each output coordinate is read from a numerical cell (\Cref{def:branched}(iv)).
By induction over the writes to numerical cells, such a cell holds one of three things, which are the three cases of the trichotomy.
It may hold the result of a numerical operation; such a result is an element of $F$.
It may instead hold a value copied from an input cell, directly or through a chain of copies; such a value is an input coordinate.
Or it may hold a real constant: one hard-coded in the program, one preloaded in numerical memory by the input shape, or one injected from a word cell.
The induction goes through because a cell never written holds its initial content, which is an input coordinate or a preloaded constant, and a copy holds whatever its source held.

The constants of the third kind are finitely many and fixed by the algorithm and the input shape.
The program hard-codes finitely many of them, and numerical memory, whose cells are addressed by $w$-bit words, holds at most $2^{w}$ constants preloaded by the input shape.
The program also has finitely many injection instructions, and each writes a value determined by a $w$-bit word (\Cref{def:cast}), so each can write at most $2^{w}$ values.
The word size $w$ is fixed by the input shape.

The case of a copied input value is why the hypothesis on $g$ asks for more than nonconstancy.
An algorithm that copies its input cells into the output region performs no arithmetic operation at all, and it computes the identity exactly.

Now suppose, for a contradiction, that a finite-precision algorithm $A$ computes $g$ exactly on $B$, and fix a coordinate of $g$ as in the hypothesis.
Write $g_c$ for that coordinate; it is continuous on $B$, and at every point of $B$ it equals the corresponding output coordinate of $A$.
The trichotomy is pointwise, so which of its cases holds may vary with the input.
Consider the following finitely many subsets of $B$.
For each element $a$ of $F$, take the set of points at which $g_c$ equals $a$.
For each of the $d$ input coordinates $z_i$, take the set of points at which $g_c$ equals $z_i$.
For each of the finitely many constants of the third kind, take the set of points at which $g_c$ equals that constant.
By the trichotomy, these sets cover $B$.
Each of them is closed in $B$, because it is the zero set in $B$ of the continuous function $g_c - a$, $g_c - z_i$, or $g_c$ minus the constant.

One of these finitely many closed sets has nonempty interior.
Indeed, suppose that none of the sets had nonempty interior.
Then the complement in $B$ of each set would be open and dense in $B$.
A finite intersection of open dense subsets of $B$ is dense in $B$.
For two such subsets $O_1$ and $O_2$ and a nonempty open set $Q \subseteq B$, the set $Q \cap O_1$ is nonempty and open, so it meets $O_2$.
Induction on the number of subsets extends this from two subsets to finitely many.
So the intersection of the complements would be nonempty, and a point in it would lie in none of the sets, although the sets cover $B$.
Hence one of the sets contains a subball $B' \subseteq B$.
On $B'$ the coordinate $g_c$ is then constantly equal to one element of $F$, or constantly equal to one fixed constant, or equal to one input coordinate $z_i$.
The first two contradict nonconstancy on $B'$, and the third contradicts the second half of the hypothesis, so no finite-precision algorithm computes $g$ exactly on $B$.

Finally, we check that the softmax transformer of \Cref{thm:SXYY-large} has a coordinate that, on every subball of every ball, is nonconstant and equal to no single input coordinate.
Each output entry is real-analytic on the whole input space, being the input entry in the same position plus the sum of the head outputs over all layers.
Such an entry is neither constant nor identically equal to any input coordinate.
To see this, consider the weight setting where one head's value weights are the identity and every other weight is zero.
There the added term is the average of the rows of the token matrix.
So the entry is a linear form in the token entries with at least two nonzero coefficients.
Such a form is not constant and equals no single token entry.
At this setting every weight coordinate is constant, equal to $0$ or $1$, so the entry equals no weight coordinate either.
A real-analytic function on $\mathbb{R}^{d}$ that is not identically equal to a given real-analytic function differs from it on every ball, by the identity theorem (\Cref{thm:identity}).
So the entry is nonconstant, and equal to no single input coordinate, on every subball of every ball.
\end{proof}

\section{\texorpdfstring{Proofs for \Cref{sec:consequences}}{Proofs for Section 4}}
\label{sec:app-apps}

We now supply the eAC-side ingredient and complete the proof of \Cref{thm:branched}.
Let $\zeta : \mathbb{R}^{D'} \to \mathbb{R}^{D}$ denote the affine instance map implicit in the proof of \citet[Theorem~5.1]{SXYY26}, where $D$ is the number of input coordinates of $T$, token entries and weights together.
Its number of free variables is $D' = LH(3N^2 + N)$.
The heads of all layers are numbered $1, \ldots, LH$.
For each $k \in [LH]$ the map $\zeta$ routes the entries of free matrices $A_k, C_k \in \mathbb{R}^{N \times N}$ into the query-side slots of head $k$.
They form the $N \times 2N$ matrix $\tilde{A}_k = (A_k | C_k)$, whose columns are those of $A_k$ followed by those of $C_k$.
The map routes the entries of a free matrix $B_k \in \mathbb{R}^{N \times N}$ together with identity constants into the key-side slots, forming $\tilde{B}_k = (B_k | I)$ in the same way.
It routes a free vector $D_k \in \mathbb{R}^N$ into the designated value slots, and it fixes every remaining token and weight slot to the constants of their construction (\citealp[Lemma~5.3]{SXYY26}), which we call the \emph{template} of $\zeta$.

Let $\Phi^{\mathrm{sm}} := T \circ \zeta$ be the transformer as a function of the free variables alone.
For each head $k$ and row $i \in [N]$, write $S_{ki} := \sum_{j} \exp((\tilde{A}_k \tilde{B}_k^{\top})_{ij})$ for the exponential row sum of head $k$ at row $i$.
By \citet[Lemma~5.3]{SXYY26}, the output of $\Phi^{\mathrm{sm}}$ contains the entries
\[
Y_{i, 1} = \sum_{k = 1}^{LH} \frac{S_{ki}}{1 + S_{ki}}
\qquad \text{and} \qquad
Y_{i, j + 1} = \sum_{k = 1}^{LH} \frac{D_k[j]}{1 + S_{ki}}
\qquad (i, j \in [N]),
\]
identically in the free variables.

The ingredient has two steps.
The first, \Cref{lem:eac-to-ac}, converts an eAC that agrees with a low-degree polynomial map on an open set into an arithmetic circuit that computes the map everywhere.
The second, \Cref{lem:softmax-local}, uses that conversion to prove the regional eAC bound for $\Phi^{\mathrm{sm}}$.

\Needspace{7\baselineskip}
\begin{lemma}[Local eAC-to-AC for low-degree polynomials]
\label[lemma]{lem:eac-to-ac}
Let $d \ge 2$ be a constant.
Let $f : \mathbb{R}^n \to \mathbb{R}^k$ be a map each of whose components is a polynomial of degree at most $d$.
Suppose there is an eAC $C$ of size $s$ with evaluability domain $V \subseteq \mathbb{R}^n$, and a nonempty open set $U \subseteq V$ such that $C(x) = f(x)$ for every $x \in U$.
Then there is an arithmetic circuit (using only $\{+, -, \times\}$, no $/, \exp, \ln$ gates) of size $O(d^2 (s + n))$ computing $f$ on all of $\mathbb{R}^n$.
For constant $d$ this is $O(s + n)$.
\end{lemma}

\begin{proof}[Proof of \Cref{lem:eac-to-ac}]
The proof shifts coordinates so that a point of $U$ becomes the origin, runs the formal-power-series construction of \citet[Theorem~4.1]{SXYY26} from that base point with the series truncated at degree $d$, and shifts back.
Fix a point $x_0 \in U$ and define the shifted map $\tilde f : \mathbb{R}^n \to \mathbb{R}^k$ by $\tilde f(y) := f(x_0 + y)$.
The shifted map is again a polynomial map of degree at most $d$.
Let $\tilde C$ be the eAC obtained from $C$ by prepending a gate to each input wire $i$.
That gate adds $x_0^{(i)}$, the $i$th coordinate of $x_0$.
Then $|\tilde C| = s + n$, and the evaluability domain of $\tilde C$ is $\tilde V := V - x_0$.
The circuit $\tilde C$ agrees with $\tilde f$ on the nonempty open neighborhood $\tilde U := U - x_0$ of the origin.

At $y = 0$ (corresponding to $x = x_0 \in V$), every $/$ gate of $\tilde C$ has a nonzero denominator and every $\ln$ gate has a positive argument.
The formal-power-series construction in the proof of \citet[Theorem~4.1]{SXYY26} uses only the values of the gates at the origin together with their finite-degree expansions in an auxiliary real parameter $z$.
The construction therefore goes through with $x_0$ as the base point, with two changes.
The series are truncated at degree $d$ rather than at degree $2$.
And since $f$ need not be homogeneous, the output is the sum of the $d + 1$ coefficient functions rather than the coefficient of $z^2$, as described below.

Each gate then maintains $d + 1$ coefficient functions, and each gate operation costs $O(d^2)$ arithmetic operations on them.
For $\times$ these are truncated Cauchy products.
For the inverse, the exponential, and the logarithm of a power series $a = \sum_j a_j z^j$ they are the order-$d$ recurrences obtained by comparing coefficients, for $1 \le j \le d$, in $a \cdot b = 1$, in $e' = a' e$ and in $a \lambda' = a'$.
The inverse $b$ has $b_0 = 1 / a_0$ and $b_j = -b_0 \sum_{i = 1}^{j} a_i b_{j - i}$.
The exponential $e$ has $e_0 = \exp(a_0)$ and $e_j = \sum_{i = 1}^{j} (i / j) \, a_i e_{j - i}$.
The logarithm $\lambda$ has $\lambda_0 = \ln(a_0)$ and $\lambda_j = \left( a_j - \sum_{i = 1}^{j - 1} (i / j) \, \lambda_i a_{j - i} \right) / a_0$.
Each coefficient takes $O(d)$ operations, and a division gate multiplies by the inverse of its denominator.
The recurrence for the inverse needs a nonzero constant term, the one for the logarithm needs a positive constant term, and the one for the exponential needs nothing.
The constant terms are the gate values at $y = 0$, which meet these conditions as shown above.
The recurrences use only $+$, $-$, $\times$, and multiplication by real constants.
The constants are the constant terms themselves, their reciprocals, exponentials and logarithms, and the rationals $p/q$ for $1 \le p \le q \le d$.
So the coefficient functions are polynomials in $y$ computed by an arithmetic circuit over $\{+, -, \times\}$.

Moreover, for every $y$ in a ball $B \subseteq \tilde U$ around the origin, the coefficient functions of a gate are the Taylor coefficients in $z$ at $z = 0$ of the gate's value at the point $z y$.
The reason is twofold.
First, $z y \in B \subseteq \tilde V$ for $|z| \le 1$.
Second, the recurrences are the power-series identities for $\times$, $/$, $\exp$, and $\ln$ at a point where each operation is defined.

Let $\tilde D$ be the arithmetic circuit that computes these coefficient functions and, for each designated wire, outputs the sum of the wire's $d + 1$ coefficient functions, at $O(d)$ further gates per wire.
For $y \in B$, the value of a designated wire at $z y$ is the corresponding coordinate of $\tilde f(z y)$.
As a function of $z$ this coordinate is a polynomial of degree at most $d$.
Its coefficients are the homogeneous components of that coordinate evaluated at $y$, and its value at $z = 1$ is the coordinate of $\tilde f(y)$.
Hence the sum of the coefficient functions agrees with $\tilde f$ on $B$, and, both sides being polynomials in $y$, on all of $\mathbb{R}^n$.
The designated wires that are gates or shifted inputs number at most $s + n$, and a designated constant is output as itself, so $\tilde D$ is an arithmetic circuit of size $O(d^2 (s + n))$ computing $\tilde f$ on all of $\mathbb{R}^n$.
Compose $\tilde D$ with the inverse shift $x \mapsto x - x_0$, which adds $n$ subtraction gates.
The result is an arithmetic circuit $D$ of size $O(d^2 (s + n))$ computing $f$ on all of $\mathbb{R}^n$.
\end{proof}

The lemma is a local form of a conversion that \citet{SXYY26} prove globally, and the next remark compares the two.

\begin{remark}[Comparison with the eAC-to-AC conversion of \citet{SXYY26}]
\label[remark]{rem:eac-to-ac-comparison}
The eAC-to-AC conversion of \citet[Theorem~4.1]{SXYY26} establishes the corresponding statement for homogeneous quadratic forms, and under the stronger hypothesis that the eAC $C$ is evaluable on all of $\mathbb{R}^n$.
Their proof generalizes the formal-power-series argument of \citet{Str73} from $\{+, -, \times, /\}$-circuits to eACs by handling $\exp$ and $\ln$ gates as additional cases in the inductive construction of each gate's expansion in the auxiliary parameter.
The construction depends only on the value of each gate at a single base point (which they take to be the origin) and on local power-series identities; no other property of the global evaluability domain is used.

Our \Cref{lem:eac-to-ac} makes this locality explicit.
Shifting a base point $x_0 \in U$ to the origin gives a circuit that is evaluable at the origin and agrees with the shifted target on a neighborhood of it.
These are the two facts about the base point that the construction uses.
The first supplies the constants of the recurrences, and the second, with a polynomial identity, supplies the correctness of the output.
The conditions \citet{SXYY26} impose at the base point, nonzero denominators for $/$ gates and positive arguments for $\ln$ gates, are exactly the conditions for $x_0$ to lie in the evaluability domain $V$.

The adaptation has three costs.
It adds $2 n$ shift gates, $n$ before the construction and $n$ after it.
Truncating the series at degree $d$ costs a factor $O(d^2)$.
And each output becomes a sum of its $d + 1$ coefficient functions.
\end{remark}

With the local conversion in hand, we prove the regional eAC bound for the transformer.

\begin{lemma}[Local eAC lower bound for the transformer of \citet{SXYY26}]
\label[lemma]{lem:softmax-local}
Let $\omega > 2$.
Every eAC whose evaluability domain contains a nonempty open set $U \subseteq \mathbb{R}^{D'}$ and which agrees with $\Phi^{\mathrm{sm}}$ on $U$ has size at least $LH \cdot N^{\omega - o(1)} - O(LH \cdot N^2)$.
\end{lemma}

\begin{proof}[Proof of \Cref{lem:softmax-local}]
We first derive an identity that recovers every product entry $(A_k B_k^{\top})_{ij}$ from two first derivatives of the output.
We then use the Extended Baur--Strassen Theorem to compute those derivatives inside every eAC that agrees with $\Phi^{\mathrm{sm}}$ on $U$, so that the matrix-multiplication lower bound applies.
Consider the scalar readouts $f := \sum_{i} Y_{i, 1}$ and $g := \sum_{i} Y_{i, i + 1}$, each a sum of $N$ output entries.
Since $(\tilde{A}_k \tilde{B}_k^{\top})_{ij} = (A_k B_k^{\top})_{ij} + C_k[i, j]$, the chain rule gives, identically in the free variables,
\[
\frac{\partial f}{\partial C_k[i, j]} = \frac{\partial S_{ki} / \partial C_k[i, j]}{(1 + S_{ki})^2}
= \frac{\exp\left( (A_k B_k^{\top})_{ij} + C_k[i, j] \right)}{(1 + S_{ki})^2},
\qquad
\frac{\partial g}{\partial D_k[i]} = \frac{1}{1 + S_{ki}},
\]
exactly as computed in the proof of \citet[Theorem~5.1]{SXYY26}.
Both derivatives are strictly positive at every point of $\mathbb{R}^{D'}$, and consequently their logarithms satisfy
\[
\ln \frac{\partial f}{\partial C_k[i, j]} - 2 \ln \frac{\partial g}{\partial D_k[i]} - C_k[i, j] = (A_k B_k^{\top})_{ij}.
\]
This identity holds for every value of the auxiliary matrices $C_k$.

Fix a nonempty open $U \subseteq \mathbb{R}^{D'}$ and an eAC as in the statement, with evaluability domain containing $U$ and agreeing with $\Phi^{\mathrm{sm}}$ on $U$, and let $s$ be its size.
Appending the two readouts ($O(N)$ addition gates) yields eACs of size $s + O(N)$ agreeing with $f$ and with $g$ on $U$.
Apply the Extended Baur--Strassen Theorem (\Cref{thm:baur-strassen}) to each, with $n = D' = LH(3 N^2 + N)$ inputs.
It gives an eAC of size $O(s + LH \cdot N^2)$ that computes all first-order partials of the two circuit functions, with an evaluability domain containing the original one.
The two circuit functions agree with $f$ and $g$ on the open set $U$, and both are continuously differentiable there.
So the computed partials agree with $\partial f / \partial C_k[i, j]$ and $\partial g / \partial D_k[i]$ on $U$.
On $U$ these values are strictly positive, so $\ln$ gates may be applied to them.
Append $O(LH \cdot N^2)$ further $\ln$, subtraction, and constant-multiplication gates, including one subtraction of the \emph{input variable} $C_k[i, j]$ per output.
By the logarithmic identity displayed above, the result is an eAC of size $O(s + LH \cdot N^2)$ whose outputs on $U$ are the quantities $(A_k B_k^{\top})_{ij}$ for all $k, i, j$.

The map so computed is a polynomial map of degree $2$ in the inputs, constant in the $C$- and $D$-variables.
So \Cref{lem:eac-to-ac} yields an arithmetic circuit over $\{+, -, \times\}$ of size $O(s + LH \cdot N^2)$ computing it on all of $\mathbb{R}^{D'}$.
Substituting arbitrary constants for the $C$- and $D$-variables (a substitution into a division-free circuit, adding no gates) leaves an arithmetic circuit computing the $LH$ independent matrix products $(A_k B_k^{\top})_k$ of pairwise disjoint indeterminate matrices.
The matrix-multiplication lower bound (\Cref{thm:mm-lb}) then gives $O(s + LH \cdot N^2) \ge LH \cdot N^{\omega - o(1)}$.
That is, $s \ge LH \cdot N^{\omega - o(1)} - O(LH \cdot N^2)$, the absolute constant in the $O(\cdot)$ being absorbed into the $N^{-o(1)}$.
The absorption is legitimate even though the number $r = LH$ of products may grow with $N$, for two reasons.
The constant depends on none of $N$, $L$ and $H$.
And the $o(1)$ of \Cref{thm:mm-lb} does not depend on $r$.
\end{proof}

\begin{remark}[Deferring the slice substitution]
\label[remark]{rem:defer-slice}
The proof of \citet[Theorem~5.1]{SXYY26} substitutes $C\leftarrow0$ into the derivative circuit before taking logarithms.
The regional extraction retains $C$ as an input and subtracts it after taking logarithms.
It then applies \Cref{lem:eac-to-ac} and specializes the resulting division-free circuit.
This order makes every intermediate operation valid on the original region of agreement, including regions disjoint from the slice $C=0$.
\end{remark}

The regional bound and \Cref{thm:lifting} together give the corollary.

\begin{rst}[\Cref{thm:branched}]
Suppose $\omega\ge2$.
Let $T$ be the transformer of \Cref{thm:SXYY-large} with softmax attention.
Every numerically-branched Word-RAM algorithm with bit-reading computing $T$ uses time at least
\[
LH \cdot N^{\omega - o(1)}.
\]
\end{rst}

\begin{proof}[Proof of \Cref{thm:branched}]
Let $\mathcal{A}$ be a numerically-branched Word-RAM algorithm with bit-reading computing $(X, W) \mapsto T_W(X)$ in worst-case time $T_{\mathcal{A}}$.
The input consists of the token matrix and the attention weights.
If $\omega=2$, apply lifting directly to the quadratic regional bound of \Cref{lem:transformer-quadratic}.
Now suppose $\omega>2$.
We turn $\mathcal{A}$ into an algorithm computing $\Phi^{\mathrm{sm}}$ at an additive cost of $O(LH \cdot N^2)$, and then apply \Cref{thm:lifting} to it, with the regional bound of \Cref{lem:softmax-local} as its hypothesis.

Hardwire the affine instance map $\zeta$ into $\mathcal{A}$ without new cells, on inputs of shape $(N, L, H)$, as follows.
For each free variable, take as its input cell one cell of the input region of $\mathcal{A}$ into which $\zeta$ routes it.
Preload every input cell of $\mathcal{A}$ to which $\zeta$ assigns a constant with that constant.
Preload every further slot into which $\zeta$ routes a free variable with $0$.
\Cref{def:branched}(iv) allows both preloadings, since these cells are no longer inputs.
A straight-line prefix, whose addresses are fixed by the shape, copies each free variable into its further slots, if any, at $O(LH \cdot N^2)$ copies in all.
The prefix makes the program depend on the shape $(N, L, H)$.
The application of \Cref{thm:lifting} fixes this shape throughout.
This yields a numerically-branched Word-RAM algorithm with bit-reading that uses the cells and the word size of $\mathcal{A}$ and computes $\Phi^{\mathrm{sm}}$ on $\mathbb{R}^{D'}$ in time $T_{\mathcal{A}} + O(LH \cdot N^2)$.

By \Cref{lem:softmax-local}, every eAC agreeing with $\Phi^{\mathrm{sm}}$ on a nonempty open subset of $\mathbb{R}^{D'}$ has size at least $LH \cdot N^{\omega - o(1)} - O(LH \cdot N^2)$.
So \Cref{thm:lifting} with $P_* = \mathbb{R}^{D'}$ gives $T_{\mathcal{A}} + O(LH \cdot N^2) \ge LH \cdot N^{\omega - o(1)} - O(LH \cdot N^2)$, and the claim follows by absorbing the quadratic terms into the exponent's $o(1)$.
\end{proof}

\Needspace{14\baselineskip}
The same method extends to transformers whose MLPs are not the identity.

\begin{corollary}[Sigmoid- and GLU-MLP transformers in numerically-branched Word-RAM]
\label[corollary]{cor:sigmoid-glu}
Suppose $\omega\ge2$.
\begin{enumerate}
\item[(a)] Let $T'$ be the transformer of \Cref{thm:SXYY-large} with its identity MLPs replaced by the gated linear units of \citet[Proposition~B.2]{SXYY26}, for an arbitrary activation $\sigma$ with $\sigma(c) \ne 0$ for some $c$.
Then every numerically-branched Word-RAM algorithm with bit-reading computing $T'$ uses time at least $LH \cdot N^{\omega - o(1)}$.
\item[(b)] Let $T''$ be the transformer of \Cref{thm:SXYY-large} with its identity MLPs replaced by the one-hidden-layer perceptrons of \citet[Proposition~B.8]{SXYY26}, for an activation $\sigma$ that is real-analytic on $\mathbb{R}$ and eAC gradient efficient in the sense of \citet[Definition~B.7]{SXYY26}.
That is, $\sigma(0) \ne \sigma(1)$, and there is a function $h$ with $\sigma' = h \circ \sigma$ such that $\sigma$, $\sigma^{-1}$ and $h$ are computable by eACs of size $O(1)$.
Then the same bound holds for $T''$.
\end{enumerate}
\end{corollary}

\begin{proof}[Proof of \Cref{cor:sigmoid-glu}]
Part (a).
By \citet[Proposition~B.2]{SXYY26}, the gated linear unit with the weights chosen there computes the identity on all of $\mathbb{R}^{m}$.
So $T'$ and the transformer $T$ of \Cref{thm:SXYY-large} are the same function of the token matrix and the attention weights, the MLP weights being fixed.
An algorithm computing $T'$ therefore computes $T$, and \Cref{thm:branched} gives the bound.
The identity follows from $x \mapsto (x/z) \odot (\sigma(c) \mathbf{1}) = x$ for $z := \sigma(c)$.

Part (b).
If $\omega=2$, \Cref{lem:sigmoid-quadratic} gives $\Omega(LHN^2)$ time by lifting on the original input space.
Now suppose $\omega>2$.
We apply the unparametrized form of \Cref{thm:lifting}, with $P_* = \mathbb{R}^{D'}$, and verify its hypothesis.
The hypothesis requires a \emph{regional} eAC bound: a bound on every eAC agreeing with $\Phi'' := T'' \circ \zeta$ on a nonempty open set that its evaluability domain contains, where $\zeta$ is the instance map of \Cref{sec:app-apps}.
We carry out the layer-peeling extraction of \citet[Lemma~B.10]{SXYY26} regionally, with the substitution $C \leftarrow 0$ deferred at every layer as in \Cref{lem:softmax-local}.

\emph{What $\Phi''$ computes.}
The perceptron weights are fixed at the values of \citet[Proposition~B.8]{SXYY26}, as the MLP weights are in part (a).
The perceptron of \citet[Proposition~B.8]{SXYY26} applies $\sigma$ entrywise to the first $N + 1$ entries of its row and, to the remaining entries, an affine function of $\sigma$ that fixes $0$ and $1$.
On the template of $\zeta$ the remaining columns hold only $0$ and $1$ and no head writes into them, so they are preserved at every layer (\citealp[Claim~B.9]{SXYY26}).
Since every head reads only those columns, each head $k$ outputs at every layer the matrix $Y^{(k)}$ of \citet[Lemma~5.2]{SXYY26}.
In the rows $i \in [N]$ its entries are $Y^{(k)}[i, 1] = S_{ki} / (1 + S_{ki})$ and $Y^{(k)}[i, j + 1] = D_k[j] / (1 + S_{ki})$, with $S_{ki}$ the exponential row sum defined at the start of \Cref{sec:app-apps}.

Fix $i \in [N]$ and a column $c \in \{1, i + 1\}$.
Write $u^{(\ell)}_{i, c}$ for the entry $(i, c)$ of the stream entering the perceptron of layer $\ell$, and $x^{(\ell)}_{i, c} := \sigma(u^{(\ell)}_{i, c})$ for the entry leaving it, for $\ell \in [L]$.
Let $x^{(0)}_{i, c}$ denote the entry $(i, c)$ of the input token matrix.
Then $x^{(0)}_{i, c} = 0$, because the first $N + 1$ columns of the template are zero, and
\[
u^{(\ell)}_{i, c} = x^{(\ell - 1)}_{i, c} + \sum_{k \text{ in layer } \ell} Y^{(k)}[i, c], \qquad \ell \in [L].
\]
The output entries of $\Phi''$ are $Y_{i, c} = x^{(L)}_{i, c}$, and the readouts are $f := \sum_i x^{(L)}_{i, 1}$ and $g := \sum_i x^{(L)}_{i, i + 1}$.
Each $u^{(\ell)}_{i, c}$ is real-analytic on $\mathbb{R}^{D'}$, being built from the activation $\sigma$, the exponential, sums, and divisions by $1 + S_{ki} > 0$.
It depends on the variables of a head $k$ only when $k$ lies in a layer $t \le \ell$.
Since the perceptron acts entrywise, the entry $(i, c)$ of the stream is fed by the entries $(i, c)$ of the head outputs alone.

For a head $k$ of layer $\ell$ and $j \in [N]$, the chain rule through the layers $\ell, \dots, L$ therefore gives, identically in the free variables,
\begin{align*}
\frac{\partial f}{\partial C_k[i, j]} &= \pi^{(\ell)}_{i, 1} \cdot \frac{\exp\left( (A_k B_k^{\top})_{ij} + C_k[i, j] \right)}{(1 + S_{ki})^2}, \qquad \frac{\partial g}{\partial D_k[i]} = \pi^{(\ell)}_{i, i + 1} \cdot \frac{1}{1 + S_{ki}}, \\ \pi^{(\ell)}_{i, c} &:= \prod_{t = \ell}^{L} \sigma'(u^{(t)}_{i, c}).
\end{align*}
Here $\pi^{(\ell)}_{i, c}$, defined on the second line, is the product of the activation derivatives at the entries $(i, c)$ entering the perceptrons of layers $\ell$ through $L$.
The two formulas rest on four facts.
First, the variable $C_k[i, j]$ enters the summands of $f$ only through $Y^{(k)}[i, 1]$.
Likewise, the variable $D_k[i]$ enters the summands of $g$ only through $Y^{(k)}[i, i + 1]$.
Second, neither $x^{(\ell - 1)}_{i, c}$ nor a head of layer $\ell$ other than $k$ depends on these variables.
Third, the layers above $\ell$ see them only through $x^{(\ell)}_{i, c}$.
Fourth, the second factor of each formula is the derivative of $Y^{(k)}[i, c]$ computed in \Cref{lem:softmax-local}.

\emph{A region where the activation derivatives do not vanish.}
The extraction below divides by the products $\pi^{(\ell)}_{i, c}$, so we first shrink the region of agreement to one on which none of them vanishes.
Let $U \subseteq \mathbb{R}^{D'}$ be a nonempty open set on which some eAC agrees with $\Phi''$, as in the regional bound that the hypothesis needs.
Let $Z \subseteq \mathbb{R}$ be the zero set of $\sigma'$.
Since $\sigma$ is real-analytic and $\sigma(0) \ne \sigma(1)$, the derivative $\sigma'$ is real-analytic and not identically zero, so $Z$ is closed and discrete.
Each $u^{(t)}_{i, c}$ is nonconstant on $\mathbb{R}^{D'}$, for the following reason.
Take any head $k$ of layer $t$.
The entry $u^{(t)}_{i, 1}$ is strictly increasing in $C_k[i, 1]$, since $S_{ki}$ is strictly increasing in $C_k[i, 1]$ and the map $S \mapsto S / (1 + S)$ is strictly increasing.
Likewise, $u^{(t)}_{i, i + 1}$ is strictly increasing in $D_k[i]$, with slope $1 / (1 + S_{ki}) > 0$.

Hence the closed set $E_{t, i, c} := \{ z \in \mathbb{R}^{D'} : u^{(t)}_{i, c}(z) \in Z \}$ has empty interior.
Indeed, suppose an open ball lay inside it.
The image of that ball under $u^{(t)}_{i, c}$ would be connected and would lie in the discrete set $Z$, so it would be a single point.
Then $u^{(t)}_{i, c}$ would be constant on the ball and, by the identity theorem (\Cref{thm:identity}), on all of $\mathbb{R}^{D'}$, which it is not.
A nonempty open set minus a closed set with empty interior is nonempty and open.
So removing the finitely many $E_{t, i, c}$ from $U$ one at a time leaves a nonempty open $U' \subseteq U$ on which every $\sigma'(u^{(t)}_{i, c})$, and hence every $\pi^{(\ell)}_{i, c}$, is nonzero.

\emph{The extraction.}
Let $\mathcal{C}$ be an eAC of size $s$ with evaluability domain containing $U$ and agreeing with $\Phi''$ on $U$.
Let $U'$ be as above.
Append the readouts $f$ and $g$ and apply \Cref{thm:baur-strassen} to each, as in \Cref{lem:softmax-local}.
The result is an eAC of size $O(s + LH \cdot N^2)$, with evaluability domain containing $U$, that computes on $U$ all partials $\partial f / \partial C_k[i, j]$ and $\partial g / \partial D_k[i]$.
A copy of $\mathcal{C}$ kept beside it, at $s$ further gates, carries the outputs $Y_{i, 1}$ and $Y_{i, i + 1}$.

The maps $\sigma^{-1}$ and $h$ are defined on the range $\sigma(\mathbb{R})$ of the activation.
The two identities $\sigma^{-1} \circ \sigma = \mathrm{id}$ and $\sigma' = h \circ \sigma$, which hold on $\mathbb{R}$, require this.
An eAC computes a map only on a set inside its evaluability domain (\Cref{def:eac}), so the eACs of size $O(1)$ for $\sigma^{-1}$ and for $h$ are evaluable on $\sigma(\mathbb{R})$.
Every argument fed below to the eACs for $\sigma^{-1}$ and for $h$ is a value $x^{(\ell)}_{i, c}$ of $\sigma$ with $\ell \ge 1$.
We append gates layer by layer, from layer $L$ down to layer $1$.
At each layer $\ell$ we maintain wires carrying $x^{(\ell)}_{i, c}$ and $\pi^{(\ell)}_{i, c}$, for all $i \in [N]$ and $c \in \{1, i + 1\}$.
By the identities above and induction over the appended gates, every gate is evaluable on $U'$ and every wire named carries the stated function on $U'$.

At the start, $x^{(L)}_{i, c}$ is the output $Y_{i, c}$ and $\pi^{(L)}_{i, c} = \sigma'(u^{(L)}_{i, c}) = h(x^{(L)}_{i, c})$, at $O(N)$ gates.
At layer $\ell$, for each head $k$ of the layer and all $i, j \in [N]$, form two quotients.
They are $q_{k, i, j} := (\partial f / \partial C_k[i, j]) / \pi^{(\ell)}_{i, 1}$ and $r_{k, i} := (\partial g / \partial D_k[i]) / \pi^{(\ell)}_{i, i + 1}$.
Both divisions are legal on $U'$, and there the quotients equal the two strictly positive fractions displayed above.
Then $(A_k B_k^{\top})_{ij} = \ln q_{k, i, j} - 2 \ln r_{k, i} - C_k[i, j]$ on $U'$, exactly as in \Cref{lem:softmax-local}, at $O(H N^2)$ gates for the layer.
The head readouts are $Y^{(k)}[i, 1] = 1 - r_{k, i}$ and $Y^{(k)}[i, i + 1] = D_k[i] \cdot r_{k, i}$, since $S / (1 + S) = 1 - 1 / (1 + S)$.
This is the source's recomputation of the layer's readouts, with $S_{ki}$ read off $r_{k, i}$ at generic $C$ rather than re-exponentiated from the recovered products at $C = 0$.

If $\ell \ge 2$, three assignments pass from layer $\ell$ to layer $\ell - 1$.
First, $u^{(\ell)}_{i, c} := \sigma^{-1}(x^{(\ell)}_{i, c})$.
Second, $x^{(\ell - 1)}_{i, c} := u^{(\ell)}_{i, c} - \sum_{k \text{ in layer } \ell} Y^{(k)}[i, c]$.
Third, $\pi^{(\ell - 1)}_{i, c} := h(x^{(\ell - 1)}_{i, c}) \cdot \pi^{(\ell)}_{i, c}$.
The three take $O(H N)$ gates, and they are the induction step of \citet[Lemma~B.10]{SXYY26}.
The factor $h(x^{(\ell - 1)}_{i, c})$ equals $\sigma'(u^{(\ell - 1)}_{i, c})$ because $x^{(\ell - 1)}_{i, c} = \sigma(u^{(\ell - 1)}_{i, c})$.
After layer $1$ the circuit has size $O(s + LH \cdot N^2)$ and its evaluability domain contains $U'$.
Its outputs on $U'$ are $(A_k B_k^{\top})_{ij}$ for all $k, i, j$.

\emph{Closing.}
The map computed on $U'$ is a polynomial map of degree $2$ in the inputs, constant in the $C$- and $D$-variables.
So \Cref{lem:eac-to-ac} yields an arithmetic circuit of size $O(s + LH \cdot N^2)$ computing it on all of $\mathbb{R}^{D'}$.
Substituting constants for the $C$- and $D$-variables and applying \Cref{thm:mm-lb} to the $LH$ independent products gives $s \ge LH \cdot N^{\omega - o(1)} - O(LH \cdot N^2)$, as at the end of \Cref{lem:softmax-local}.
The hypothesis of \Cref{thm:lifting} therefore holds for $\Phi''$ with $P_* = \mathbb{R}^{D'}$ and this $s$, and hardwiring $\zeta$ as in the proof of \Cref{thm:branched} gives the stated bound after absorbing the quadratic terms into the exponent's $o(1)$.
\end{proof}

A rectified-linear MLP with $W_2 W_1 = I$ and $W_2 b_1 + b_2 = 0$ computes the identity wherever all its rectifiers are active, so for it \Cref{thm:lifting} is applied on a region $P_*$ where every rectifier is active.

\begin{corollary}[ReLU-MLP transformers in numerically-branched Word-RAM]
\label[corollary]{cor:relu-mlp}
Suppose $\omega\ge2$.
Let $T^{\mathrm{ReLU}}$ be the transformer whose attention layers are those of \Cref{thm:SXYY-large}, with the free variables of the affine instance map $\zeta : \mathbb{R}^{D'} \to \mathbb{R}^{D}$ of \Cref{sec:app-apps} in their slots, and whose MLPs are the row-wise rectified-linear maps $x \mapsto W_2 \mathrm{ReLU}(W_1 x + b_1) + b_2$ with parameters fixed so that
\begin{enumerate}
\item[(i)] $W_2 W_1 = I$ and $W_2 b_1 + b_2 = 0$, and
\item[(ii)] the set
\[
P_* := \{z \in \mathbb{R}^{D'} : \text{every rectified-linear pre-activation is positive at the instance } z\}
\]
is nonempty; it is then open, each pre-activation being a continuous function of the instance.
\end{enumerate}
Then every numerically-branched Word-RAM algorithm with bit-reading computing $T^{\mathrm{ReLU}}$ uses time at least
\[
LH \cdot N^{\omega - o(1)}.
\]
\end{corollary}

\begin{proof}[Proof of \Cref{cor:relu-mlp}]
On $P_*$, every rectifier acts as the identity, so each MLP acts as $x \mapsto W_2 (W_1 x + b_1) + b_2 = x$ by (i).
Hence $T^{\mathrm{ReLU}}|_{P_*}$ equals the restriction to $P_*$ of $\Phi^{\mathrm{sm}} = T^{\mathrm{id}} \circ \zeta$, where $T^{\mathrm{id}}$ is the identity-MLP softmax transformer of \Cref{thm:SXYY-large}.

If $\omega=2$, \Cref{lem:softmax-quadratic} supplies the regional bound $LHN^2-N$ on $P_*$, so lifting gives $\Omega(LHN^2)$ time.
Now suppose $\omega>2$.
We verify the hypothesis of \Cref{thm:lifting} with the same $P_*$ and with $s := LH \cdot N^{\omega - o(1)} - O(LH \cdot N^2)$.
Let $\mathcal{C}$ be an eAC whose evaluability domain contains a nonempty open subset $U \subseteq P_*$ with $\mathcal{C} = T^{\mathrm{ReLU}}$ on $U$.
On $U$ we have $T^{\mathrm{ReLU}} = \Phi^{\mathrm{sm}}$, so $\mathcal{C}$ agrees on $U$ with $\Phi^{\mathrm{sm}}$.
Hence \Cref{lem:softmax-local} gives $|\mathcal{C}| \ge s$ directly.

The hypothesis of \Cref{thm:lifting} is thus satisfied.
The target $T^{\mathrm{ReLU}}$ is already expressed in the free variables of $\zeta$, so the stated Word-RAM bound follows after absorbing the quadratic term into the exponent's $o(1)$.
\end{proof}

The corollary asks for two conditions on the parameters, and the next remark shows that they can be met together.

\begin{remark}[The two conditions are simultaneously satisfiable, and the degenerate case]
\label[remark]{rem:relu-conditions}
Conditions (i) and (ii) of \Cref{cor:relu-mlp} are compatible.
Take $W_1 = W_2 = I$, $b_1 = c \mathbf{1}$, and $b_2 = -c \mathbf{1}$, where the real constant $c$ is fixed below.
The MLP is then $x \mapsto \mathrm{ReLU}(x + c \mathbf{1}) - c \mathbf{1}$, which satisfies (i).
It acts as the identity exactly where every coordinate of the stream is at least $-c$.
Fix an instance $z_0$ and take $c$ larger than the largest absolute coordinate, over all layers, of the stream of the identity-MLP transformer $T^{\mathrm{id}}$ at the input $\zeta(z_0)$.
Then every pre-activation is positive at $z_0$.
The proof is by induction on the layers: once the rectifiers of the earlier layers act as identities, the stream entering layer $\ell$ is that of $T^{\mathrm{id}}$, whose coordinates exceed $-c$.
Every pre-activation being a continuous function of the instance, $P_*$ is then a nonempty open neighborhood of $z_0$, so (ii) holds.
This example gives a piecewise analytic target with a hard open region.
Indeed, in the last layer an output entry $(i, j + 1)$ is $\max(u, -c)$ for the entry $u$ entering the perceptron, and $u$ is affine and strictly increasing in $D_k[j]$ for a head $k$ of that layer, so it takes every real value, and the output has a corner where $u = -c$, at which it is not real-analytic.

A second construction implements the identity globally.
Suppose the parameters are chosen so that the rectified-linear MLP computes the identity on all of $\mathbb{R}^{m}$.
This happens for the classical pair $W_1 = (I | -I)^{\top}$ and $W_2 = (I | -I)$, for which $\mathrm{ReLU}(x) - \mathrm{ReLU}(-x) = x$ identically.
For this pair both conditions fail: (i) because $W_2 W_1 = 2I$, and (ii) because the two pre-activations $x$ and $-x$ are never simultaneously positive.
The target then equals $\Phi^{\mathrm{sm}}$ on all of $\mathbb{R}^{D'}$, however, so \Cref{lem:softmax-local,lem:softmax-quadratic} and the unparametrized form of \Cref{thm:lifting} apply directly, with the same conclusion.
\end{remark}

\begin{remark}[Perceptron constructions and regional extraction]
\label[remark]{rem:appendix-b}
The GLU case uses the identity realization of \citet[Proposition~B.2]{SXYY26}; the ReLU case uses identity on an open region.
Both then apply \Cref{lem:softmax-local} for $\omega>2$ and the corresponding quadratic regional bounds for $\omega=2$.
For the sigmoid case, \citet[Proposition~B.8, Claim~B.9, and Lemma~5.2]{SXYY26} supply the perceptron weights, preservation of the template columns, and single-head readouts.
These give nested compositions through the layers.
The proof of \Cref{cor:sigmoid-glu}(b) adapts the layer-peeling induction of \citet[Lemma~B.10]{SXYY26} to an open set with nonzero activation derivatives, keeping the auxiliary matrices free at each layer.
The extraction recovers all products with $O(s+LH\cdot N^2)$ gates from a circuit of size $s$.
\end{remark}

The last corollary concerns matrix multiplication itself.

\begin{rst}[\Cref{cor:matmul} (Matrix multiplication in numerically-branched Word-RAM)]
Suppose $\omega\ge2$.
Every numerically-branched Word-RAM algorithm with bit-reading computing the matrix product $A B$ for $A, B \in \mathbb{R}^{N \times N}$ uses time at least
\[
N^{\omega - o(1)}.
\]
\end{rst}

\begin{proof}[Proof of \Cref{cor:matmul}]
We verify the hypothesis of \Cref{thm:lifting} for the matrix product, with $P_* = \mathbb{R}^{2N^2}$.
If $\omega=2$, \Cref{lem:matmul-quadratic} gives the regional bound $N^2$, so lifting applies directly.
Now suppose $\omega>2$.
The matrix-product map $(A, B) \mapsto A B$ is bilinear, hence a polynomial map of degree $2$ on $\mathbb{R}^{2 N^2}$.
By \Cref{thm:mm-lb}, every arithmetic circuit over $\{+, -, \times\}$ computing the matrix product has size at least $N^{\omega - o(1)}$.
Since the matrix product is a quadratic polynomial map, \Cref{lem:eac-to-ac} extends this bound to every eAC whose evaluability domain contains a nonempty open subset of $\mathbb{R}^{2 N^2}$ on which the eAC agrees with the product.
Indeed, \Cref{lem:eac-to-ac} turns such an eAC of size $s$ into an arithmetic circuit of size $O(s + N^2)$ computing the product, so $O(s + N^2) \ge N^{\omega - o(1)}$.
That is, $s \ge N^{\omega - o(1)} - O(N^2)$ with the constant factor absorbed into the $o(1)$.
Since $\omega > 2$, this is $N^{\omega - o(1)}$.
The hypothesis of \Cref{thm:lifting} is thus satisfied with $P_* = \mathbb{R}^{2N^2}$ and this $s$, and the bound transfers to numerically-branched Word-RAM.
\end{proof}

\Needspace{16\baselineskip}
\section{The Case \texorpdfstring{$\omega=2$}{omega = 2}}
\label{sec:omega-two}

A direct dependence on the original attention-weight coordinates supplies the quadratic baseline for the Transformer bound.
Throughout this appendix, $N\ge2$, $L,H\ge1$, and $r:=LH$ is the total number of heads.

\subsection{A Quadratic Regional Bound for the Transformer}

\begin{lemma}[Quadratic regional Transformer lower bound]
\label[lemma]{lem:transformer-quadratic}
Let $T$ be the softmax transformer of \Cref{thm:SXYY-large}, evaluated as a function of the token matrix and all attention weights.
For every nonempty open set $U\subseteq\mathbb{R}^{D}$, every eAC $C$ whose evaluability domain contains $U$ and which agrees with $T$ on $U$ satisfies
\[
|C|\ge rN^2-N,
\]
where $D$ is the number of original token and attention-weight input coordinates.
\end{lemma}

\begin{proof}
Write $m:=2N+3$ and number all heads across the layers by $k\in[r]$.
On the template of $\zeta$, the token matrix is
\begin{equation}
\label{eq:quadratic-template}
X_0=
\begin{pmatrix}
0_{N\times(N+1)}&I_N&\mathbf{1}_{N\times1}&0_{N\times1}\\
0_{1\times(N+1)}&0_{1\times N}&0&1
\end{pmatrix},
\end{equation}
where $I_N$ is the $N\times N$ identity matrix and $\mathbf{1}_{N\times1}$ is the all-ones column.
For each head, its query and key weights have the blocks
\begin{align}
W_{Q,k}[N+2:2N+1,\,1:2N]&=(A_k\mid C_k),\label{eq:quadratic-query}\\
W_{K,k}[N+2:2N+1,\,1:2N]&=(B_k\mid I_N),\label{eq:quadratic-key}
\end{align}
where the indices are one-based and $[a:b,c:d]$ denotes the submatrix on the indicated inclusive row and column ranges.
All other query and key entries are zero.
The value weights are zero except for
\[
(W_{V,k})_{2N+2,1}=1,
\qquad
(W_{V,k})_{2N+3,j+1}=D_k[j]\quad(j\in[N]),
\]
where $A_k,B_k,C_k\in\mathbb{R}^{N\times N}$ and $D_k\in\mathbb{R}^N$ are the free variables of $\zeta$.
The query and key blocks are padded by zero columns to dimension $m\times m$.

In particular,
\begin{equation}
\label{eq:quadratic-coordinates}
\vartheta_{kij}:=(W_{Q,k})_{N+1+i,N+j}=C_k[i,j],
\qquad k\in[r],\quad i,j\in[N],
\end{equation}
where $\vartheta_{kij}$ denotes a coordinate of the original attention-weight input.
These $rN^2$ coordinates are pairwise distinct, and varying a single $C_k[i,j]$ varies precisely that original coordinate while keeping every other original coordinate fixed.

Each head writes only into the first $N+1$ columns of the stream.
The remaining $N+2$ columns are unchanged by attention and by the identity MLPs, so induction over the layers shows that they retain their values in $X_0$.
Thus every head sees the same template columns, and its first $N$ attention rows have scores $A_kB_k^\top+C_k$ with an additional sentinel score zero.
The first-column output entries therefore satisfy
\[
T(X_0,W)_{i,1}=\sum_{k=1}^{r}\frac{S_{ki}}{1+S_{ki}},
\qquad
S_{ki}:=\sum_{j=1}^{N}\exp\bigl((A_kB_k^\top)_{ij}+C_k[i,j]\bigr),
\]
where $W$ denotes the tuple of all attention weights and $S_{ki}$ is the exponential row sum of head $k$ at row $i\in[N]$.
Define the scalar readout on the full original input space by
\[
F(X,W):=\sum_{i=1}^{N}T(X,W)_{i,1}.
\]
On the template, differentiation gives
\[
\frac{\partial F}{\partial\vartheta_{kij}}
=\frac{\exp\bigl((A_kB_k^\top)_{ij}+C_k[i,j]\bigr)}{(1+S_{ki})^2}.
\]
At the common original input $z_\star$ obtained by setting all $A_k,B_k,C_k,D_k$ to zero while retaining the template constants, this becomes
\begin{equation}
\label{eq:quadratic-witness}
\frac{\partial F}{\partial\vartheta_{kij}}(z_\star)
=\frac{1}{(N+1)^2}\ne0
\qquad(k\in[r],\ i,j\in[N]).
\end{equation}

The scalar map $F$ is real-analytic on the connected space $\mathbb{R}^{D}$.
Indeed, each layer consists of polynomial operations, exponentials, divisions by positive softmax denominators, and residual additions.
Each of these partial derivatives is consequently real-analytic and not identically zero.
The identity theorem for real-analytic functions implies that none of them vanishes identically on a nonempty open subset of $\mathbb{R}^{D}$.

Now let $C$ agree with $T$ on a nonempty open $U$ in its evaluability domain.
Append $N-1$ addition gates to form an eAC $C_F$ agreeing with $F$ on $U$, so that
\[
|C_F|\le |C|+N-1.
\]
If some input $\vartheta_{kij}$ were not an ancestor of the scalar output of $C_F$, that output would have zero partial derivative with respect to $\vartheta_{kij}$ throughout $U$.
Agreement with $F$ on the open set $U$ would contradict the preceding paragraph.
Hence all $rN^2$ distinct input coordinates are ancestors of that output.

For the ancestor subgraph of a single output, let $a,b,u$ be the numbers of source nodes, binary gates and unary gates, respectively.
After forgetting edge directions the graph is connected, so
\[
a+b+u-1\le 2b+u,
\qquad b\ge a-1,
\]
where the edge bound follows from fan-in at most two for arithmetic gates and one for $\exp$ and $\ln$.
Here $a\ge rN^2$, giving
\[
|C|+N-1\ge |C_F|\ge b\ge rN^2-1.
\]
Thus $|C|\ge rN^2-N$ as claimed.
\end{proof}

The constant in this bound is uniform in the number of heads: $rN^2-N\ge\tfrac12 rN^2$ for $N\ge2$.

\subsection{Matrix Multiplication}

\begin{lemma}[Quadratic regional matrix-multiplication lower bound]
\label[lemma]{lem:matmul-quadratic}
For every nonempty open set $U\subseteq\mathbb{R}^{2N^2}$, every eAC whose evaluability domain contains $U$ and which agrees with $(A,B)\mapsto AB$ on $U$ has size at least $N^2$.
\end{lemma}

\begin{proof}
Consider
\[
J(A,B):=\sum_{i=1}^{N}\sum_{j=1}^{N}(AB)_{ij},
\qquad
\frac{\partial J}{\partial A_{ik}}=\sum_{j=1}^{N}B_{kj},
\qquad
\frac{\partial J}{\partial B_{kj}}=\sum_{i=1}^{N}A_{ik},
\]
where $J$ is the sum of the product entries and $i,k,j\in[N]$ index the input matrices.
At the all-ones matrices each displayed partial derivative equals $N$.
These derivatives are nonzero polynomials, so none vanishes identically on any nonempty open $U$.
An eAC of size $s$ agreeing with $AB$ on $U$ can be extended by $N^2-1$ additions to compute $J$ on $U$.
Its scalar output must depend on all $2N^2$ original inputs.
The same ancestor-graph count gives
\[
s+N^2-1\ge2N^2-1,
\qquad s\ge N^2.
\qedhere
\]
\end{proof}

\subsection{Other Perceptrons and the Free-Variable Target}

\begin{lemma}[Quadratic regional bound for the free-variable transformer]
\label[lemma]{lem:softmax-quadratic}
Every eAC agreeing with $\Phi^{\mathrm{sm}}=T\circ\zeta$ on a nonempty open subset of $\mathbb{R}^{D'}$ contained in its evaluability domain has size at least $rN^2-N$.
\end{lemma}

\begin{proof}
For the scalar readout $f:=\sum_{i=1}^{N}\Phi^{\mathrm{sm}}(z)_{i,1}$, direct differentiation gives
\[
\frac{\partial f}{\partial C_k[i,j]}(z)
=\frac{\exp\bigl((A_kB_k^\top)_{ij}+C_k[i,j]\bigr)}{(1+S_{ki})^2}>0
\qquad(z\in\mathbb{R}^{D'}),
\]
where $z$ is the vector of free inputs and $S_{ki}$ is the positive exponential row sum of head $k$ at row $i$.
All $rN^2$ entries of the matrices $C_k$ are distinct direct inputs of $\Phi^{\mathrm{sm}}$.
Appending the $N-1$ additions of this readout to an agreeing eAC of size $s$ and applying the same ancestor-graph count gives $s+N-1\ge rN^2-1$.
\end{proof}

On the open region $P_*$ of \Cref{cor:relu-mlp}, the ReLU target equals $\Phi^{\mathrm{sm}}$.
This gives its quadratic regional bound on every nonempty open subset of that same $P_*$.
The globally identity ReLU realization in \Cref{rem:relu-conditions} uses the same lemma on $\mathbb{R}^{D'}$.
The GLU realization in \Cref{cor:sigmoid-glu}(a) is identical to $T$ on its full original input space, so the original-input bound applies directly.

\begin{lemma}[Quadratic regional sigmoid-MLP lower bound]
\label[lemma]{lem:sigmoid-quadratic}
Let $T''$ be the transformer of \Cref{cor:sigmoid-glu}(b), with its MLP weights fixed as there.
Every eAC agreeing with $T''$ on a nonempty open subset of its full token and attention-weight input space $\mathbb{R}^{D}$ contained in its evaluability domain has size at least $rN^2-N$.
\end{lemma}

\begin{proof}
Define $F''(X,W):=\sum_{i=1}^{N}T''(X,W)_{i,1}$ on $\mathbb{R}^{D}$.
The globally real-analytic activation $\sigma$, fixed affine MLP operations and positive softmax denominators make $F''$ real-analytic on this connected space.

On the template of $\zeta$, the MLPs apply $\sigma$ entrywise to the first $N+1$ columns and keep the template columns fixed, so the chain rule through successive MLPs gives, for a head $k$ in layer $\ell$,
\[
\frac{\partial(F''\circ\zeta)}{\partial C_k[i,j]}
=\pi^{(\ell)}_{i,1}
\frac{\exp\bigl((A_kB_k^\top)_{ij}+C_k[i,j]\bigr)}{(1+S_{ki})^2},
\qquad
\pi^{(\ell)}_{i,1}:=\prod_{t=\ell}^{L}\sigma'(u^{(t)}_{i,1}),
\]
where $u^{(t)}_{i,1}$ is the first-column stream entry entering the MLP in layer $t$ and $\pi^{(\ell)}_{i,1}$ is the product of its subsequent activation derivatives.
Each $u^{(t)}_{i,1}$ is real-analytic and nonconstant on $\mathbb{R}^{D'}$: a variable $C_k[i,1]$ in layer $t$ leaves preceding layers unchanged and strictly increases the current contribution $S_{ki}/(1+S_{ki})$.

The condition $\sigma(0)\ne\sigma(1)$ implies that $\sigma'$ is not identically zero.
Its zero set is discrete, so the nonconstant continuous image of $u^{(t)}_{i,1}$ cannot lie in that zero set.
Thus $\sigma'\circ u^{(t)}_{i,1}$ is a nonzero real-analytic function on $\mathbb{R}^{D'}$.
The identity theorem makes each such nonzero set open and dense, so their finite intersection is nonempty and open.
At any $z_0$ in that intersection, every displayed derivative of $F''\circ\zeta$ is nonzero.

Changing $C_k[i,j]$ on this template varies exactly the original query-weight coordinate $\vartheta_{kij}=(W_{Q,k})_{N+1+i,N+j}$.
Consequently,
\[
\frac{\partial F''}{\partial\vartheta_{kij}}\bigl(\zeta(z_0)\bigr)
=\frac{\partial(F''\circ\zeta)}{\partial C_k[i,j]}(z_0)\ne0
\qquad(k\in[r],\ i,j\in[N]).
\]
Each of these partial derivatives is real-analytic on $\mathbb{R}^{D}$ and therefore cannot vanish identically on a nonempty open subset.
Every locally agreeing eAC must have all $rN^2$ coordinates $\vartheta_{kij}$ as ancestors of the scalar readout of $N$ outputs.
Appending $N-1$ additions and applying the same scalar-output gate count proves the bound.
\end{proof}

\end{document}